\documentclass[aps,prl,notitlepage,superscriptaddress,longbibliography,twocolumn,nofootinbib,floatfix]{revtex4-2} 

\usepackage[utf8]{inputenc}
\usepackage{graphicx}
\usepackage{hyperref}
\usepackage[dvipsnames]{xcolor}
\usepackage{graphicx}

\usepackage{tikz,tikz-3dplot}
\usetikzlibrary{decorations.pathreplacing}
\usetikzlibrary{decorations.pathmorphing}
\tikzset{snake it/.style={decorate, decoration={snake,amplitude=.6mm,segment length=1.5mm}}}
\usepackage{pgfplots}

\usepackage{lipsum}

\usepackage{amsmath,amsthm,amssymb,mathtools}
\usepackage{multirow}
\usepackage{braket}
\usepackage{bbm,bm}
\usepackage[bb=boondox]{mathalfa}

\newcommand{\id}{\mathbb{1}}
\newcommand{\Tr}{\operatorname{Tr}}
\newcommand{\ii}{\operatorname{i}}
\newcommand{\ee}{\operatorname{e}}
\renewcommand{\Im}{\operatorname{Im}}
\renewcommand{\Re}{\operatorname{Re}}

\newcommand{\dyad}[1]{\vert #1 \rangle \langle #1 \vert}

\usepackage{amssymb,braket}
\usepackage{amsthm}
\usepackage{chngcntr}
\usepackage[bb=boondox]{mathalfa}
\usepackage{hyperref}
\usepackage{tikz}
\definecolor{dgreen}{rgb}{0,0.4,0}

\renewcommand{\Tr}{\mathrm{Tr}}

\makeatletter
\long\def\@makefntext#1{\parindent 1em\noindent 
 \makebox[1em][l]{\footnotesize\rm$\m@th{\arabic{footnote}}$}%
 \footnotesize\rm #1}
\def\@makefnmark{\hbox{${\arabic{footnote}}\m@th$}}
\def\@thefnmark{\arabic{footnote}}
\makeatother

\def\duzomniejsze{<\kern-.7mm<}
\def\duzowieksze{>\kern-.7mm>}

\def\textbf#1{{\bf #1}}
\def\beq{\begin{equation}}
\def\eeq{\end{equation}}
\def\be{\begin{equation}}
\def\ee{\end{equation}}
\def\ben{\begin{eqnarray}}
\def\een{\end{eqnarray}}
\def\beqa{\begin{eqnarray}}
\def\eeqa{\end{eqnarray}}
\def\eea{\end{array}}
\def\bea{\begin{array}}
\newcommand{\bei}{\begin{itemize}}
\newcommand{\eei}{\end{itemize}}
\newcommand{\bee}{\begin{enumerate}}
\newcommand{\eee}{\end{enumerate}}

\usepackage{soul}

\newtheorem{lemma}{Lemma}

\def\XXint#1#2#3{{\setbox0=\hbox{$#1{#2#3}{\int}$} \vcenter{\hbox{$#2#3$}}\kern-.5\wd0}}

\begin{document}

\title{The Page curve in a random pure Gaussian model}

\author{Erik Aurell}
\affiliation{KTH – Royal Institute of Technology, Alba Nova University Center, SE-106 91 Stockholm, Sweden}

\author{Hong-Li Zeng}
\affiliation{School of Science, Nanjing University of Posts and Telecommunications, \\ National Laboratory of Solid State Microstructures, Nanjing University, Nanjing 210093, CHINA; \\ Key Laboratory of Radio and Micro-Nano Electronics of Jiangsu Province, Nanjing, 210023, CHINA}

\begin{abstract}
\noindent
The Page curve is the von Neumann entropy of a substate of a total pure state as a function of the relative size of the substate. We consider a random pure Gaussian state model, and determine most of the corresponding Page curve in a truncated model of Hawking radiation.
\end{abstract}

\maketitle
\textit{Introduction:}
According to Hawking
~\cite{Hawking74,Hawking75} a black hole emits radiation which is thermal mode by mode, 
and according to Wald all modes 
contained in one time window are uncorrelated \cite{Wald75}.
The simplest state of Hawking radiation having these properties is a thermal Gaussian state with no correlations also between other modes. This however cannot be close to the true state of Hawking radiation 
as its entropy would be enormously larger than the entropy of a star which gave rise to a black hole~\footnote{
For an initially solar mass black hole the discrepancy is an astronomically large multiplicative factor of about $10^{19}$.}, and the entropy of an isolated or almost isolated system cannot substantially change.
In comparison to the thermal Gaussian state with no correlations between modes the actual
state of Hawking radiation must practically have zero entropy \textit{i.e.} be in a pure state. 

Hawking radiation therefore poses the mathematical problem if a total pure quantum state is compatible with the reduced state over all modes in one time interval being thermal as in Hawking's theory. This is so if certain constraints on the marginals are satisfied \cite{Klyachko2004,Klyachko2006}, which are however difficult to check in general.
If one makes the additional (more restrictive) assumption that the pure state is Gaussian (a squeezed state), checks can be made
explicitly~\cite{Eisert2008}, and are
in fact easily satisfied for all but the smallest black holes, and all modes but for those in the last time intervals \cite{Aurell2022}. 
Generally there are many such solutions, each of them characterized by correlations between modes in different time intervals. In a random Gaussian pure state model to be introduced below, typically all such mode-mode correlations are exponentially small in the ratio $\frac{M}{m_{P}}$, where $M$ is the initial mass of the black hole and $m_P$ is the Planck mass~\cite{5authors}. Hence, it is possible, and even typically the case, that a pure Gaussian quantum state can be found where the states of all single modes and all sets of modes emitted in a single time interval matches Hawking's and Wald's predictions exactly, while all other correlations vanish for all practical purposes. 

A fundamental descriptor of Hawking radiation is the \textit{Page curve}~\cite{Page1980,Page1993}, the entropy of the state of all modes emitted from when the black hole is created (time $t_i$, as measured at infinity), until a later time $t$. This quantity $S_{BH}(t,t_i)$ will first increase from zero (at $t=t_i$, before any radiation has been emitted) then reach a maximum and then decrease back to zero at $t_f$ when the black hole has ceased to exist. All the matter and energy which was in the star has then been converted to Hawking radiation, and by assumption the initial entropy of the star was relatively vanishingly small. In~\cite{3authors} one of us computed the entropy of a relatively small subset of modes, which for $S_{BH}(t,t_i)$ means for times $t$ such that $\frac{t-t_i}{t_f-t_i}\ll 1$. Here we will consider the full curve, though with certain additional assumptions introduced below.

The results in this work are: 
(\textit{i}) 
we show how the approach
developed in~\cite{3authors} can, in principle, be used to compute the Page curve. This eventually requires solving for matching projections of low-rank perturbations of a high-dimensional algebraic matrix equation, a task which does not look feasible at this time.
(\textit{ii}) we show that if modes of frequency some fraction of the Hawking temperature (and larger) are removed from the problem, the algebraic matrix equation reduces to matrix inversion for which the matching projections of low-rank perturbations can be computed effectively.  
(\textit{iii}) we show that the resulting solution is that of a thermal state on all modes 
in a time interval $[t_i,t]$ where each 
mode temperature is scaled down from the Hawking temperature in a mode-dependent manner.
Hence the entropy of modes emitted in 
$[t_i,t]$ 
can be given in closed form.
The solution is valid for a range
of times 
which depends on the truncation
\textit{i.e.} at a given truncation,
for $t$ not too close to $t_f$.

The modes that are removed are those populated by a number of quanta which is finite (frequencies comparable to the Hawking temperature),
and modes typically not populated at all
(frequencies above Hawking temperature).
While mathematically this is a large modification, inter alia turning an infinite-dimensional problem to a finite-dimensional problem, from a physical point of view the change is perhaps not essential. Nevertheless, to emphasize that a major simplifying assumption has been made we refer to the model solved as a truncated model of Hawking radiation. The Page curve which we find is not precisely that of Hawking radiation, but of the truncated model.

\textit{Quantum black holes, the Page curve and this work}
The task of unifying (or accommodating) quantum mechanics with gravity is a central one in Physics, and Hawking radiation is perhaps the only generally accepted effect that builds on both.
The phenomenon has thus been intensively studied for more than half a century and reviewed multiple times
\textit{e.g.}~\cite{Marolf} and~\cite{UnruhWald17}.
The recent literature 
has been dominated by  
ideas from holographic models and AdS~\cite{Almheiri2019,Penington2020}, and a partial understanding of microscopic origin of Bekenstein-Hawking entropy is believed to have been achieved through the ideas of entanglement wedges and islands~\cite{Almheiri2020,Almeiri21,Penington2022}. Recently, a family of black hole microstates were  proposed as explanation for the microscopic origin of astrophyscial black hole entropy~\cite{Balasubramanian2024b,Balasubramanian2024a}.
This work is of much more constrained scope, and does not address what happens inside a black hole at all. 
It is of even more constrained scope
than   
substituting the unknown dynamics inside a black hole with a random unitary transformation, and then estimating entanglement between Hawking radiation emitted before and after this internal mixing \cite{Hayden2007,Braunstein2013}, an approach which ultimately goes back to Page's theory of random sub-systems \cite{Page1993b}.
We are here strictly only concerned with Hawking radiation as a possible quantum state on a set of bosonic modes which can be taken to be photons scattered by the black hole in $s$ wave, and the mathematical problem to compute the entropy of a subset of this set of modes if the total state is a pure Gaussian, and all single time-slice constraints on Hawking radiation are satisfied.

\textit{The random pure Gaussian model:}
We consider a model built on a very large but finite number $N$ of bosonic modes. 
Eventually this number will be taken to be the number of modes that are substantially excited in any time interval in the life of the black hole,
\textit{i.e.} where the expected number of quanta is larger than some number $\Lambda$ which is substantially larger than one. 
However, at first we will make no such assumption, and the only modes eliminated are those of such high frequency (relative to Hawking temperature) that they are unlikely to be excited at all. 
The relation of such a model to Hawking radiation as understood on the kinematic level is mostly straightforward, has been made by one of us recently \cite{5authors}, and is for completeness summarized in appendices below.
  
In this setting
we are interested in a pure Gaussian total state, and the state of subsystem which we call \textit{Subsystem A} containing $N_A$ modes. For the Page curve Subsystem A consists of all modes in time interval $[t_i,t]$ where $t$ ranges from $t_i$ to $t_f$. The state in Subsystem A is typically mixed and characterized by a density operator $\rho_A$. The generalized higher purities
$\Tr\rho_{A}^x$
where $x=2,3,4,\ldots$
can be computed as Gaussian integrals (the second moment $x=2$ is ordinary purity). In a second step these quantities can be averaged to $\left\langle\Tr\rho_{A}^x\right\rangle$, and in a third step entropy can be computed by the replica trick as the derivative with respect to $x$ at $x=1$. The procedure, which starts from a coherent state representation of $\Tr\rho_{A}^x$, was introduced in \cite{3authors} and is summarized in appendices.  
Introducing a vector and a matrix in replica space, and a set of $x-1$ $2N_A$-dimensional vectors, 
\begin{eqnarray}
e^\intercal&=&\left[1,\ldots,1\right] \in\mathbb{R}^{(x-1)} \\  
J&=&\left(\begin{array}{cccc} 
    0 & 1 &  \cdots & 1 \\
    -1 & 0 &  \cdots & 1 \\
    \vdots & \vdots &   & \vdots \\
    -1 & -1 &  \cdots & 0
    \end{array}\right)\in\mathbb{R}^{(x-1)\times(x-1)} \\
v&=&\left[{r}^{(1)},\dots,{r}^{(x-1)}\right]\in\mathbb{R}^{2N_A\times(x-1)}     
\end{eqnarray}
the average higher purity
is
\begin{eqnarray}
\label{eq:Tr-rho-power-x-2}
\left\langle\Tr_A
\left[\rho_{A}^x\right]\right\rangle
&=& 
\left\langle
\frac{1}{(2\pi)^{N_A(x-1)}}
\int_{\mathbb{R}^{2N_A(x-1)}}
dv\,
e^{-\frac{1}{4}\mathrm{Tr}\left[v^TC_Av \right]
}\right. \nonumber \\
&&\left.
e^{
-\frac{1}{4}e^T v^T\, C_A\, v e 
+ \frac{i}{4}\mathrm{Tr}\left[Jv^T\Omega v \right]
}\right\rangle.
\end{eqnarray}
A total pure Gaussian state is determined by its correlation matrix which can be written $C=S^\intercal S$ where $S$ is a symplectic transformation. The random pure Gaussian state model is defined by a flat measure over all elements in the symplectic group $Sp(2N,\Re)$, constrained by a complete set of marginals. In the Hawking radiation problem these marginals are all the time intervals, and the constraints are that the reduced density matrix in each time interval  matches the theory of Hawking and Wald.
Following 
\cite{3authors}
we label the marginal sets or blocks by $l$ and the constraint correlation matrices characterizing the Gaussian mixed states on these sets as $\widehat{C}_l=\oplus_{k\in l}\mu_k \mathbf{1}_2^{(k)}$ where $k$ 
label the modes in one time interval, $\mu_k=1+2\langle n\rangle_k$, and
$\langle n\rangle_k$ is the expected number of quanta in that mode.
The constraints can then be implemented as $\prod_l \delta^{n_l(2n_l-1)}\left(\Pi_l S^\intercal S \Pi_l^\intercal - \widehat{C}\right)$, where $n_l$ is the number of modes in set $l$, and $\Pi_l$ is the projection on set $l$. 

In \cite{5authors} this model was used to compute the distribution of mode-mode correlations and probability of mode-mode entanglement when all blocks consisted of single modes (only Hawking's result on single mode marginals was taken into account, not Wald's result on zero mode-mode correlations in one time interval).
In \cite{3authors} the model was extended to blocks consisting of several modes and the computation of mode-mode correlations was generalized to the computation of the entropy of the reduced density in subsystem A. 
This turned out to be the exactly the same as if all modes in subsystem A where thermal at temperatures given by the constraints $\widehat{C}_l$, a result analogous to
\cite{Page1993b}. However, if in that case the statement only holds if the dimension of the Hilbert space of the subsystem is much smaller than the Hilbert space of the total system, in
the approach of \cite{3authors} it holds if the number of modes $N_A$ in the subsystem is much smaller than the total number of modes $N$. For the Page curve this means $t-t_i\ll t_f-t_i$, \textit{i.e.} only the very beginning of the Page curve.

We note that without the constraints the flat measure on $S$ is not normalizable as the symplectic group is not compact.
Finally, it is convenient to start from the flat measure on real quadratic $2N\times 2N$ matrices and enforce symplicity by a second constraint $\delta^{N(2N-1)}(S^\intercal\Omega S-\Omega)$ where $\Omega$ is the symplectic form. Both sides are antisymmetric, and there are hence $N(2N-1)$ independent constraints of this type. 

\textit{The Fourier representation}
The two sets of constraints can be implemented by a set of matrix Fourier variables $A=\{A_l\}$ for the marginals, and one matrix Fourier variable $B$ for symplecticity.
The square matrix $S$ can then be integrated out which yields the representation
\begin{eqnarray}
\label{eq:Tr-rho-power-x-3}
\left\langle\Tr_A
\left[\rho_{A}^x\right]\right\rangle
&=& 
\frac{
\int 
D_2^{-N}
\,
e^{\frac{i}{4}\mathrm{Tr}\left[Jv^T\Omega v \right]
}\,
{\rm e}^{-\ii
\Tr\left[ \Omega B+ A\widehat{C}\right]}
}
{
(2\pi)^{N_A(x-1)}
\int 
\,
D_1^{-N}
{\rm e}^{-\ii
\Tr\left[ \Omega B+ A\widehat{C}\right]}
}
\end{eqnarray}
where the denominator gives the normalization, and the two determinants from integrating out $S$ are given by
\begin{eqnarray}
\label{eq:D_1-definition}
D_1(A,B)&=&
\det\left[
-\ii A+B\right]
\\
\label{eq:D_2-definition}
D_2(A,B,v)&=&
\det\left[Q(v)
-\ii A+B\right]
\end{eqnarray}
$Q(v)$ here stands for the quadratic form $\frac{1}{4}v_A\left(\mathbf{1}_{x-1} +e\,e^\intercal\right)v_A^\intercal$
inherited from \eqref{eq:Tr-rho-power-x-2}
.
Details of the construction are given in \cite{3authors}, where also convergence factors characterized by auxiliary parameters $\epsilon$ 
and $\tilde{\epsilon}$ are included. The integrals can be evaluated by expansion around stationary phase, as done for $N_A\ll N$ in \cite{3authors}. Here we will first carry out this calculation by another argument which also extends to $N_A\sim N$, and then consider fluctuations around the stationary point.

\textit{Stationary phase and the unperturbed solution}
The first step is to realize that the variational equation for $B$ is a proper matrix equation with an in principle exact solution in terms of the other constraint matrices $A_l$. Introducing the auxiliary  
symmetric matrix
\begin{equation}
\label{eq:symplectic-C-def}
C=\left(Q -\ii\sum_l \Delta A_l\right) 
\end{equation}
it can be represented as  \begin{equation}
\label{eq:symplectic-S-def}
S C S^\intercal =D \equiv \hbox{block-diag}\left(\lambda_k\mathbf{1}_2^{(k)}\right)
\end{equation}
where $S$ is a symplectic transformation
and $\lambda_k$ the symplectic eigenvalues of $C$.
This is legitimate since as it will turn out that the stationary state solution for $A_l$ is purely imaginary, such that $C$ is a real symmetric matrix which is also positive.
Let $M=C^{\frac {1}{2}}(\ii\Omega)C^{\frac {1}{2}}$ be a hermitian matrix with paired eigenvalues $\pm\lambda_k$
and corresponding eigenvectors $\ket{k,\pm}$; the $\lambda_k$
are the symplectic eigenvalues of $C$.
Then the $2^N$ possible solutions for $B$ as an antisymmetric matrix are 
\begin{eqnarray}
\label{eq:B-result}
B &=&  \sum_k
\left(\frac{N}{2\lambda_k}
+s_k \sqrt{1+\frac{N^2}{4\lambda_k^2}}
\right)
C^{\frac {1}{2}}\Big(\dyad{k,+}-
\nonumber \\
&&\qquad\qquad
\dyad{k,-}
    \Big)
C^{\frac {1}{2}}
\end{eqnarray}
where
$s_k$ are signs.
For a derivation, see 
\eqref{eq:B-reduced-with-s_k}. 
The second step is to realize that
the constraints determining the other Fourier matrices are
\begin{eqnarray}
\label{eq:C-hat-variational}
\widehat{C}_l &=&
\Pi_l
C^{-\frac {1}{2}}\sum_k
\Big[\left(\frac{N}{2}
-s_k \sqrt{\frac{N^2}{4}+\lambda_k^2}\right)
\Big(\dyad{k,+}+ \nonumber \\
&&
\dyad{k,-}
\Big)\Big]
C^{-\frac {1}{2}} 
\Pi_l^\intercal
\end{eqnarray}
with the same set of signs $s_k$, 
\eqref{eq:B-tilde-times-D-simplified}.

The condition that $\widehat{C}_l$ is a positive matrix selects out the choice of all signs negative.
Then
\begin{eqnarray}
\label{eq:C-hat-variational-using-M}
\widehat{C}_l &=&
\Pi_l
\left[
C^{-\frac {1}{2}}
g(M)
C^{-\frac {1}{2}}
\right]
\Pi_l^\intercal \\
\label{eq:B-in-terms-of-M}
B &=&- 
C^{\frac {1}{2}}
M\frac{1}{g(M)}C^{\frac {1}{2}}
\end{eqnarray}
with
$g(x)=\frac{N}{2}
+\sqrt{\frac{N^2}{4}+x^2}$ and
$g(M)$ defined by spectral calculus,
see Appendix~\ref{sec:B-and-D_2}. 
The equation~
\eqref{eq:C-hat-variational-using-M}
is the same matching of projections as
\eqref{eq:C-hat-variational} with a choice of signs, while
\eqref{eq:B-in-terms-of-M} gives $B$ as a derived quantity in terms of $C$
and $M=C^{\frac {1}{2}}(\ii\Omega)C^{\frac {1}{2}}$.
The determinants $D_1$
\eqref{eq:D_1-definition}
and $D_2$ \eqref{eq:D_2-definition}
in \eqref{eq:Tr-rho-power-x-3}
can both be written
\begin{equation}
\label{eq:determinants-1-and-2}
    D_{1/2} = \det C\,\cdot\, 
    \det\left(\mathbf{1}-
M\frac{1}{g(M)}\right)   
\end{equation}
with $C$ as in
\eqref{eq:symplectic-C-def}.
The case when $Q$ is zero (the unperturbed problem) is straight-forward. Blocks then do not couple, hence each $-iA_l$ can be solved for in terms of $\widehat{C}_l$ only. Moreover, the constraint matrices $\widehat{C}_l$ commute with the symplectic form in the block $\Omega_l$, and a solution can be sought as
$-i A_l^{(0)}=\oplus_{k\in l}\lambda_k^{(0)} \mathbf{1}_2^{(k)}$. The constraint
reduces to a relation between symplectic eigenvalues $\mu_k =
N[(2\lambda_k^{(0)})^{-1}+\sqrt{N^{-2}+(2\lambda_k^{(0)})^{-2}}]$ with solution
\begin{equation}
\label{eq:zero-order-solution-A}
\lambda_k^{(0)} = \frac{N\mu_k}{\mu_k^2-1}
\end{equation}
The other constraint matrix $B$ is similarly
\begin{equation}
B^{(0)}=N\sum_k 
\frac{-1}{\mu_k^2-1}
(i\Omega_2^{(k)})
\end{equation}
and the unperturbed determinant is
\begin{equation}
D_1=\det\left[-iA^{(0)}
+B^{(0)}\right]
=\det\frac{N}{\widehat{C}+i\Omega}
\end{equation}
The same solution extends to the case when subsystem A is contained within one block $l$ as $-i A_l$ in that block can then be adjusted to compensate for all of the perturbation $Q$; this is 'Case A' discussed in 
Appendix~\ref{sec:higher-fluctuations}, and yields the result of small subsystem found in \cite{3authors}. 

\textit{The perturbed solution and an ansatz}
The unperturbed solution for $A$ and $B$ is a block diagonal matrix proportional to $N$ and the perturbation $Q$ is low-rank matrix. It would therefore seem that a solution at nonzero $Q$ can be found in perturbation theory; however, after considerable effort this has not been achieved. The main obstacle is that while a theory of low-rank perturbations of matrix algebraic equations exists~\cite{Higham2008,Beckermann2018,Fasi2023,Shmueli2023}, it is hard to use to get a handle on 
\eqref{eq:C-hat-variational-using-M}
to solve for $C$, and from that the matrices $A_l$ in terms of the constraint matrices $\widehat{C}_l$ and a perturbation $Q$ which acts between the blocks. More generally, while $N^{-1}$ is a small parameter, $N$ is also the dimension of the matrices $A$ and $B$, and perturbation theory where dimensionality scales inversely with the perturbation can be non-trivial~\cite{Mario-comment}.  

However, \eqref{eq:C-hat-variational-using-M} simplifies considerably if each symplectic eigenvalue $\lambda_k$
of $M$ can be taken to be small compared to $N$. Then $g(M)$ is almost the constant matrix $N\times\mathbf{1}$ and 
\eqref{eq:C-hat-variational-using-M}
reads 
\begin{equation}
\widehat{C}_l =
N\Pi_l
\left[
C^{-1}
\right]
\Pi_l^\intercal
\end{equation}
which is a problem of low-rank perturbation of a matrix inverse.
Comparing to
\eqref{eq:zero-order-solution-A}
the approximation should be accurate when 
$\mu_k/(\mu_k^2-1)\ll 1$ or 
$\mu_k \gg 1$. Hence the result to be obtained cannot be considered a solution for the Page curve of Hawking radiation proper, but for a truncated model where modes that are not highly populated have been eliminated. 

With this proviso, low-rank perturbations of matrix inverses are covered by the well-known 
Sherman–Morrison–Woodbury formula, which can be leveraged to arrive at
(for details, see
Lemma~\ref{eq:constraint-equation-solution-A} in Appendix)
\begin{eqnarray}
\label{eq:solution-for-A-at-Q}
    -i A_l^{(Q)} 
&=& N\widehat{C}_l^{-1} 
- \frac{1}{4} v_l A^{-1} v_l^T \\
A &=& 
\left(\mathbf{1}_{x-1} 
+e\,e^\intercal\right)^{-1}
+ \frac{1}{4N}(v^T\widehat{C}v)
\end{eqnarray}
When
$\mu_k \gg 1$, $N\widehat{C}_l^{-1}$ is the same as 
the previously derived unperturbed solution $-i A_l^{(0)}$
and
$A$ is a replica-space ($x-1$-dimensional) matrix which depends on a global quadratic form in the integration variables ($\frac{1}{4N}(v^T\widehat{C}v)$), and which determines the solutions $-i A_l^{(Q)}$ in each block. As we will see, $A$ can simply be determined self-consistently.
The other constraint matrix is
in this solution
\begin{eqnarray}
\label{eq:solution-for-B-at-Q}
B^{(Q)} 
&=& -\frac{1}{N}
C^{(Q)}(i\Omega) C^{(Q)} 
=  - N \widehat{C}^{-1} (i\Omega)\widehat{C}^{-1} -\nonumber\\
&&
\widehat{C}^{-1}
(\ii\Omega)
\frac{1}{4}
v\left[\left(\mathbf{1}_{x-1} +
e\,e^\intercal\right)
- A^{-1}\right]
v^\intercal -
\nonumber \\
&&
\frac{1}{4}
v\left[\left(\mathbf{1}_{x-1} +
e\,e^\intercal\right)
- A^{-1}
\right]
v^\intercal
(\ii\Omega)
\widehat{C}^{-1} -
\nonumber \\
&&
\frac{1}{16}
v\left[\left(\mathbf{1}_{x-1} +
e\,e^\intercal\right)
- A^{-1}
\right]
\frac{1}{N}(v^\intercal (\ii\Omega)
v) \nonumber \\
&&\qquad
\left[\left(\mathbf{1}_{x-1} +
e\,e^\intercal\right)
- A^{-1}
\right]
v^\intercal
\end{eqnarray}
see Appendix|\ref{sec:B-and-D_2},
and the
perturbed determinant is
\begin{equation}
D_2=\det\left[Q-iA^{(Q)}
+B^{(Q)}\right]
\end{equation}
Hence all stationary point terms
in \eqref{eq:Tr-rho-power-x-2}
are in principle known and one can proceed to integrating over $v$.
Before doing so the contributions from fluctuations in $A$ and $B$ around 
the stationary points $A^{(Q)}$
and $B^{(Q)}$ however have to be evaluated.

\textit{The fluctuation determinants}
Expanding determinant $D_2$ around the stationary point we have
\begin{eqnarray}
D_2(A,B,v) &=&
D_2(A^{(Q)},B^{(Q)},v) \,\,
{\rm e}^{\,\sum_n \frac{(-1)^{n+1}}{n}
\Tr\left[Z^n\right]} \nonumber \\ 
Z&=&\frac{1}{Q(v)-\ii A^{(Q)}+ B^{(Q)}}
\left(-\ii\delta A+ \delta B\right)
\nonumber
\end{eqnarray}
To quadratic order the integral over $\delta B$ gives back
$D_2(A^{(Q)},B^{(Q)},v)$ to power 
$N-\frac{1}{2}$, a consequence of integrating the anti-symmetric projection of the direct product of two copies of the operator, see 
Section~\ref{sec:fluctuations-in-B}
The net effect of integrating over $\delta B$ is hence to change the exponent in \eqref{eq:Tr-rho-power-x-3}
from $-N$ to $-\frac{1}{2}$.
The quadratic integral over $\delta A$
is over $L$ smaller matrices $\delta A_l$, each of them of size $n_l$, and each of them against the inverse of an operator proportional to $N$ and a small rank perturbation. 
The dimension of the matrix here does not increase as the inverse of the perturbation, \textit{i.e.} not as $N$ but as $n_l$, and one finds that in the $N$ tending to infinity limit the small-rank perturbation drops out. Hence the contributions from the fluctuations in $\delta A$ are the same in the numerator as in the dominator in    
\eqref{eq:Tr-rho-power-x-3} and therefore cancel, for a derivation 
see 
Section~\ref{sec:fluctuations-A}.

\textit{The self-consistent solution for $A$ and the Page curve}
The results arrived at up to here can be summarized as 
\begin{eqnarray}
\label{eq:final-result-1}
\left\langle\Tr_A
\left[\rho_{C_A}^x\right]\right\rangle
&=& 
\frac{1}
{(2\pi)^{N_A(x-1)}}
\int_{\mathbb{R}^{2N_A(x-1)}}
dv\,
{\rm e}^{\frac{i}{4}\mathrm{Tr}\left[Jv^T\Omega v \right]
-\frac{1}{4}\mathrm{Tr}\left[
v^\intercal
\widehat{C}v \right]}
\nonumber \\
&&
{\rm e}^{
-\frac{1}{2}\Tr_{x-1}
\left(
\left[v^\intercal \widehat{C}^{-1}
v\right]
A'\right)
-\frac{1}{16N}\Tr_{x-1}
\left(
\left[v^\intercal
(\ii\Omega)
v\right]
A'\right)^2} \nonumber \\
&& 
{\det}_{x-1}\left(\mathbf{1}_{x-1}+\frac{1}{4}
A'
\left[\frac{1}{N} (v^\intercal
\widehat{C}v) \right]\right)^{-\frac{1}{2}}
\end{eqnarray}
where as before 
$A= 
\left(\mathbf{1}_{x-1} 
+e\,e^\intercal\right)^{-1}
+ \frac{1}{4N}(v^T\widehat{C}v)$
and $A'$ stands for 
$\left(\mathbf{1}_{x-1} 
+e\,e^\intercal\right) - A^{-1}$.
In deriving
\eqref{eq:final-result-1} we
have used all the terms 
\eqref{eq:Tr-rho-power-x-3}
with cancellations between the numerator 
and denominator and exchanging the 
exponents $-N$ for $-\frac{1}{2}$,
the solutions for $A$ and $B$
in \eqref{eq:solution-for-A-at-Q}
and \eqref{eq:solution-for-B-at-Q}, and the expression for the determinants in
\eqref{eq:determinants-1-and-2} where one term which is practically equal to one has been dropped for clarity. 
From here we can find a self-consistent solution for $A$ as follows.
On the one hand 
$\frac{1}{4N}(v^T\widehat{C}v)$ has been
assumed a self-averaging quantity equal to 
$A-\left(\mathbf{1}_{x-1} 
+e\,e^\intercal\right)^{-1}
$ (where $A$ is left to be determined), and on the other this average can be estimated from the
integrals over $v$ in
\eqref{eq:final-result-1}, and clearly depends on the correlation matrices of the corresponding Gaussian distribution.
This leads to the simple relation
\begin{equation}
A = \frac{N}{N-N_A} \left(\mathbf{1}_{x-1} 
+e\,e^\intercal\right)^{-1}
\end{equation}
The determinant in \eqref{eq:final-result-1} can be estimated as
\begin{eqnarray}
{\det}_{x-1}\left(\mathbf{1}_{x-1}+\frac{1}{4}
A'
\left[\frac{1}{N} (v^\intercal
\widehat{C}v) \right]\right)^{-\frac{1}{2}} &&\nonumber \\
= 
\left(
\frac{1-\frac{N_A}{N}+(\frac{N_A}{N})^2}{1-\frac{N_A}{N}}\right)^{-\frac{x-1}{2}} &&
\end{eqnarray}
and does not depend on the $v$ (self-averaging). As it will be a small correction it will from here on be dropped.
It is further self-consistent to neglect the
quartic terms in the exponent in
\eqref{eq:final-result-1} as also only giving a small correction
(for an argument, see 
Section~\ref{sec:beyond-quadratic-integrals}).
The remaining integral over $v$
in~\eqref{eq:final-result-1}
was carried out in
eq.~B42 in \cite{3authors} and gives
\begin{eqnarray}
\label{eq:final-result-4}
\left\langle\Tr_A
\left[\rho_{C_A}^x\right]\right\rangle
&=& 
\prod_{i}
\frac{2^x}
{\left(q_A\mu_i +1\right)^x - \left(q_A\mu_i -1\right)^x }
\end{eqnarray}
with $q_A=\frac{N-N_A}{N}$ and the product going over modes in subset $A$.
This is precisely the same result as for a thermal state where the expected number of quanta $\langle n\rangle_k = \frac{1}{2}(\mu_k-1)$ in each mode has been shifted down to
$\langle n'\rangle_k = \frac{1}{2}(q_A\mu_k-1)$.
Clearly the result can only be correct when $q_A\Lambda\geq 1$ where $\Lambda={\rm min}_{i\in\,{\rm subset}\, A} \left[\mu_i\right]$. Hence it is a result which holds for the truncated model only, and for a time (size of subset $A$) limited by the truncation.
Finally, by differentiating 
\eqref{eq:final-result-4}
with respect to $x$ and $x=1$ one
obtains 
\begin{eqnarray}
\label{eq:final-result-5}
\left\langle\Tr_A
\left[-\rho_{C_A}\log\rho_{C_A}\right]\right\rangle
&=& 
\sum_{i\in\,\mathrm{subset}\, A}
\Bigg[
\frac{q_A\mu_i +1}{2}\log\frac{q_A\mu_i +1}{2}
\nonumber \\
&&\quad -  \frac{q_A\mu_i -1}{2}\log\frac{q_A\mu_i -1}{2} 
\Bigg]
\end{eqnarray}
\textit{Conclusions:}
We have presented a strictly kinematic theory of Hawking radiation, with the aim to understand if the Page curve (entropy of a subsystem vs size of subsystem) can be understood as a typical effect of a random ensamble of pure states that match the predictions of Hawking theory for the single-time marginals. We have show this to be the case for a truncated model where modes of frequency from up to some fraction of the Hawking temperature have been eliminated. Hence only modes populated by many quanta have been retained in the truncated model, making it akin to a quasi-classsical limit.
In this setting the expected entropy of a subsystem can be described very simply: it is the same as in completely mixed thermal state on the same modes, where however the temperature of each mode has been shifted down from the Hawking temperature by an amount such that the number of quanta
has been changed from $\langle n\rangle_k = \frac{1}{2}(\mu_k-1)$ to
$\langle n'\rangle_k = \frac{1}{2}(q_A\mu_k-1)$, where $q_A=\frac{N-N_A}{N}$ is the relative size of the subsystem remainder.
In the limit of a small subsystem 
($q_A\approx 1$) the mode temperatures are not changed and the
expected entropy of the subsystem is the same as in completely mixed thermal with the Hawking temperatures, which is the result found in \cite{3authors}.

From a general point of view the investigations presented here give reason to hope that the full Page curve can be understood as a typical property of very high-dimensional quantum states satisfying appropriate constraints, without requiring the solution of challenging problems in quantum gravity nor of the dynamics inside black holes.

\textbf{Acknowledgements.}
We thank Mario Kieburg and Lucas Hackl and the 
AI tools ChatGPT and Claude for many discussions.
Some results obtained ChatGPT 
are presented in Appendix~\ref{sec:primal-dual-optimization}
as potentially of interest, although not used here.

\bibliography{bibliography,GaussianHawking,QBH}

\clearpage

\begin{widetext}

\appendix

\setcounter{secnumdepth}{2} 

\begin{center}
  \textbf{\large Appendices}
\end{center}
\vspace{0.5em}


\section{Introduction and background}
\label{sec:background}
\subsection{Gaussian states}
\label{sec:Gaussian-states}
To fix the notation
we summarize some facts about Gaussian bosonic states, mixed and pure, following
\cite{Serafini}.
On $N$ harmonic oscillators  we 
have ladder operators $\{\hat{a}_k,\hat{a}_k^{\dagger}\}_{k=1}^N$ which commute between different oscillators, and satisfy
$\left[\hat{a}_k,\hat{a}_k^{\dagger}\right]=\mathbf{1}$ on the same oscillator. For an oscillator of frequency $\omega_k$ and mass $m_k$
the standard position and momentum operators are 
$\hat{q}_k=\sqrt{\frac{\hbar}{2m_k\omega_k}}\left(\hat{a}_k+\hat{a}_k^{\dagger}\right)$
and $\hat{p}_k=\ii\sqrt{\frac{\hbar\omega_km_k}{2}}\left(\hat{a}_k^{\dagger}-\hat{a}_k\right)$
which satisfy
$\left[\hat{q}_k,\hat{p}_k\right]=
\ii\hbar\mathbf{1}$.
For a discussion of Gaussian states it is however more convenient to introduce dimension-less quadrature operators 
$\hat{q}_k=\frac{1}{\sqrt{2}}\left(\hat{a}_k+\hat{a}_k^{\dagger}\right)$
and $\hat{p}_k=\frac{\ii}{\sqrt{2}}\left(\hat{a}_k^{\dagger}-\hat{a}_k\right)$
which satisfy
$\left[\hat{q}_k,\hat{p}_k\right]=
\ii\mathbf{1}$.
The relations are then inverted by
$\hat{a}_k=\frac{1}{\sqrt{2}}\left(\hat{q}_k+\ii\hat{p}_k^{\dagger}\right)$
and $\hat{a}^{\dagger}_k=
\frac{1}{\sqrt{2}}\left(\hat{q}_k-\ii\hat{p}_k^{\dagger}\right)$.
The states of one harmonic oscillator are $\ket{n},n=0,1,2,\ldots$, and the ladder operators act on these states as 
$\hat{a}\ket{n}=\sqrt{n}\ket{n-1}$
and $\hat{a}^{\dagger}\ket{n}=\sqrt{n+1}\ket{n+1}$. A general state (density matrix) on $N$ harmonic oscillators is
\begin{equation}
\hat{\rho}
= \sum_{n_1,\ldots,n_N; \atop
n'_1,\ldots,n'_N}
c_{n_1,\ldots,n_N;n'_1,\ldots,n'_N}
\ket{n_1,\ldots,n_N}
\bra{n'_1,\ldots,n'_N}
\end{equation}
where the $N$-fold infinite-dimensional matrix $c$ is hermitian, positive and of trace one.
The characteristic function of the density matrix is a function of $N$ complex parameters $\alpha_1,\alpha_2,\ldots,\alpha_N$ defined as
\begin{equation}
\chi_{\rho}
\left(\alpha_1,\ldots,\alpha_N\right)
= \Tr\left[
\rho\, \prod_k \hat{D}^{(k)}_{\alpha_k}
\right]
\end{equation}
where $\hat{D}^{(k)}_{\alpha_k}={\rm e}^{\alpha_k\hat{a}_k^{\dagger}-\alpha_k^*\hat{a}_k}$ is the displacement operator on the $k$'th oscillator with parameter $\alpha_k$. 
Displacement operators acting on different oscillators commute while the product of two displacement operators acting on the same oscillator satisfy
$\hat{D}_{\alpha}\hat{D}_{\beta}={\rm e}^{\left(\alpha\beta^*-\alpha^*\beta\right)/2}\hat{D}_{\alpha+\beta}$.

Gaussian states are the subset of  states on $N$ harmonic oscillators where the characteristic functions are Gaussian. For centered Gaussians they are completely determined by the correlation functions of the quadrature variables as
\begin{equation}
\chi_{C}
\left(\mathbf{r}\right)
= {\rm e}^{-\frac{1}{4}
\mathbf{r}\Omega^T C\Omega\mathbf{r}}
\end{equation}
where $\mathbf{r}=(q_1,p_1,q_2,p_2,\ldots)$,
the real pair $(q_k,p_k)$ is determined by the complex number $\alpha_k$,
$\Omega=\otimes_k \left(\begin{array}{cc} 0 & -1 \\ 1 & 0 \end{array}\right)_k$ is the symplectic form, and 
\begin{equation}
C^{ab} =\Tr\left[\rho\left(\hat{\xi}^a\hat{\xi}^b+\hat{\xi}^b\hat{\xi}^a\right)\right]
\end{equation}
where $a$ and $b$ range over all phase space coordinates corresponding to the quadrature operators $\hat{\xi}^a$ and $\hat{\xi}^b$.
The correlation matrix is real, symmetric and positive and for a quantum state also has to satisfy the Robertson-Schr\"odinger uncertainty relation that the hermitian matrix $C+\ii\Omega$ is positive.

Any positive symmetric $2N$-dimensional matrix can be written 
\begin{equation}
    C = S D S^T
\end{equation}
where $D$ is positive diagonal with repeated eigenvalues 
$D=\left(\lambda_1,\lambda_1,\lambda_2,\lambda_2,\ldots\right)$ and $S$ is symplectic. 
The $N$ positive numbers
$\left(\lambda_1,\lambda_2,\ldots\right)$ are known as the symplectic eigenvalues of $C$.
The defining relation for a matrix to be symplectic is $\Omega=S\Omega S^T$, which together with the Robertson-Schrödinger implies that none of the symplectic eigenvalues of the correlation function of a quantum Gaussian state can be less than one. 
Gaussian pure states are those for which $C=SS^T$
and all the symplectic eigenvalues of its correlation function $C$ are one.
Gaussian mixed states are those for which at least one of the symplectic eigenvalues is larger than one.  

A harmonic oscillator has an energy operator
\begin{equation}
    \hat{H}_k
= \hbar\omega_k 
\left(
\hat{a}^{\dagger}_k \hat{a}_k
+\frac{1}{2}\mathbf{1}\right)
= 
\frac{1}{2 m_k}\omega_k^2
\hat{q}_k^2
+
\frac{1}{2m_k}
\hat{p}_k^2
\end{equation}
where the second equality is
written in terms of standard position and momentum operators.
A thermal equilibrium state at inverse temperature $\beta$ is
\begin{equation}
\rho^{\rm th}_k(\beta)
= \frac{1}{Z_k(\beta)}
{\rm e}^{-\hbar\beta\omega_k 
(\hat{a}^{\dagger}_k \hat{a}_k
+\frac{1}{2})
}
= 
\frac{1}{Z_k(\beta)}
\sum_n 
{\rm e}^{-\hbar\beta\omega_k (n+\frac{1}{2})}
\ket{n}\bra{n}
\end{equation}
where the partition function (normalization of the trace of the density matrix) is
$
Z_k(\beta) = \sum_n 
{\rm e}^{-\hbar\beta\omega_k (n+\frac{1}{2})}
=\frac{1}{2\sinh\frac{\hbar\beta \omega_k}{2}}$.
Thermal states on several harmonic oscillators factorize.
Hence the correlations between quadrature variables pertaining to different oscillators are zero,
and the only non-trivial elements are in the sub-matrices pertaining to one oscillator $k$:
\begin{eqnarray}
C^{\beta}_{kk} &=&
\left(\begin{array}{cc}
2\,\Tr\left[\rho^{\rm th}_k(\beta)\hat{q}_k\hat{q}_k\right]
& \Tr\left[\rho^{\rm th}_k(\beta)\left(\hat{q}_k\hat{p}_k+\hat{p}_k\hat{q}_k\right)\right] \\
\Tr\left[\rho^{\rm th}_k(\beta)\left(\hat{p}_k\hat{q}_k+\hat{q}_k\hat{p}_k\right)\right] &
2\,\Tr\left[\rho^{\rm th}_k(\beta)\hat{p}_k\hat{p}_k\right]
\end{array}
\right)=
\left(\begin{array}{cc}
\coth \frac{\hbar\beta\omega_k}{2}
& 0 \\
0 &
\coth \frac{\hbar\beta\omega_k}{2}
\end{array}
\right)
\nonumber
\end{eqnarray}
The symplectic eigenvalue of the correlation function between the quadrature variables of one harmonic oscillator of frequency $\omega_k$ in thermal equilibrium at inverse temperature $\beta$ is hence
$\mu_k = \coth \frac{\hbar\beta\omega_k}{2}$.
The mean energy of an oscillator at thermal equilibrium is
\begin{equation}
E_k(\beta)=
\frac{1}{Z_k(\beta)}
\sum_n \left(\hbar\omega_k(n+\frac{1}{2})\right){\rm e}^{-\hbar\beta\omega_k(n+\frac{1}{2})}
    = \frac{\hbar\omega_k}{2}\mu_k
\end{equation}
and the mean number of quanta in the mode is
\begin{equation}
\langle n \rangle_k =
\frac{1}{Z_k(\beta)}
\sum_n n\,{\rm e}^{-\hbar\beta\omega_k(n+\frac{1}{2})}
    = \frac{1}{2}\left(\mu_k-1\right)
\end{equation}
Conversely $\mu_k=1+2\langle n \rangle_k$, which again shows that
in a quantum thermal state
$\mu_k$ cannot be smaller than one.
The entropy is 
\begin{eqnarray}
\label{eq:entropy}
S_k(\beta) &=&
\frac{1}{Z_k(\beta)}
\sum_n\left(\hbar\beta\omega_k(n+\frac{1}{2})+\log Z_k(\beta)\right){\rm e}^{-\hbar\beta\omega_k(n+\frac{1}{2})}
\nonumber \\
&=& \frac{\hbar\beta\omega_k}{2}\mu_k
- \log 2\sinh  
\frac{\hbar\beta\omega_k}{2}
\nonumber \\
&=&
\frac{1}{2}\left(\mu_k+1\right)\log
\frac{1}{2}\left(\mu_k+1\right)
-
\frac{1}{2}\left(\mu_k-1\right)\log
\frac{1}{2}\left(\mu_k-1\right)
\end{eqnarray}
 In the application to a model of Hawking radiation there are towers of modes with frequencies $\omega_k = k\cdot\Delta\omega, k=1,2,\ldots$ (the oscillator frequencies in one time slice). At the same temperature $\beta$ for all these modes (the Hawking temperature for that time slice) only modes with $
 k\lesssim k^{\rm max}
 =
 \frac{1}{\hbar\beta \Delta\omega}$ carry non-zero mean quanta and have non-zero entropy.
 Expanding 
 $\coth \frac{\hbar\beta k \Delta \omega}{2}\sim \frac{2}{\hbar\beta k \Delta\omega}$
 the mode energies in this range are
 $\beta^{-1}$ (energy equipartition) and the mode entropies are
 $-\log\hbar\beta k \Delta\omega
 \approx\log \langle n \rangle_k$.
Higher-frequency modes will practically be in the ground state, and can be dropped; for the symplectic eigenvalues this can be stated as
 modes with $\mu_k
\leq 1+\epsilon$ are dropped, where $\epsilon$ is small error parameter.
In this manner we arrive at an adequate model of Hawking radiation with a finite (though potentially very large) number of modes $N$. 

The model we can solve 
is a more stringently truncated model where
a mode $k$ is dropped if $\mu_k$ is less than some finite cut-off $\Lambda$, or, equivalently, if $k>k(\Lambda)=\frac{2}{\hbar\beta\Delta\omega}\coth^{-1}(\Lambda)
\approx \frac{2}{\hbar\beta\Delta\omega \Lambda}$. 
This is not a dynamically correct model of the black hole evaporation process since only a fraction 
$\frac{k(\Lambda)}{k^{\rm max}}\approx
2/\Lambda$ of the energy radiated away in each time slice is accounted for,
and only
$\frac{k(\Lambda)}{k^{\rm max}}\left(1+\log\Lambda\right)
\approx \frac{2\left(1+\log\Lambda\right)}{\Lambda}$ of the entropy.
Nevertheless, this is what can eventually be done.  

Eventually we will further be interested in a transformation where
for all modes $k$  
$\mu_k\to \mu'_k=q \mu_k$, where $q$ is a number between less than one,
but sufficiently large 
so that no quantity $\mu'_k$
becomes less than one.
This can be interpreted as a 
mode-dependent temperature shift,
where the new inverse temperature for mode $k$ is
\begin{equation}
\beta_k' =
\frac{2}{\hbar\omega_k}
\coth^{-1}\left(q\,
\coth \frac{\hbar\beta_k\omega_k}{2}\right)
=\beta_k + \frac{1}{2}\left(1-q\right)
\,\sinh \hbar\beta_k\omega_k
+{\cal O}\left((1-q)^2\right)
\end{equation}
All inverse mode temperatures increase, \textit{i.e.} all mode temperatures decrease, and the temperatures of higher-frequency modes decrease more. If there is one mode such that $\mu'_k=1$, its new mode temperature is zero.

\subsection{Coherent-state representation of traces of $\rho^x$}
The approach taken is the one developed in \cite{3authors}. 
We consider average
 purity and higher purities (traces of the density matrix to any integer power equal or higher than $2$) 
$\left\langle\Tr\rho^x\right\rangle$
for $x=2,3,4,\ldots$.
The density matrix $\rho$ is Gaussian
and hence characterized by its correlation matrix; the averaging procedure will be detailed later.
Using the coherent state representation of Gaussian states in terms of the characteristic function $\chi$ 
we have 
\begin{eqnarray}
\Tr
\left[\rho^x\right]
&= &
\frac{1}{(2\pi)^{N_A(x-1)}}
\int_{\mathbb{R}^{2N_A(x-1)}} {\rm d}\,r^{(1)}\cdots{\rm d}\,r^{(x-1)}
\,e^{\frac{i}{2}\sum_{a=1}^{x-1}\sum_{b=r+1}^{x-1}(r^{(a)})^T \Omega r^{(b)}} \nonumber\\
&&\times\chi\left(r^{(1)}\right)\cdots\chi\left(r^{(x-1)}\right)
\chi\left(-\sum_a r^{(a)}\right).
\end{eqnarray}
where the $r^{(k)}$ are vectors
and $\chi$ is the characteristic function, a Gaussian function of its argument.
For a higher purity of order $x$ there are $x-1$ vectors
while for
$x=2$ (purity) there is only one vector $r$, and the exponential (which arises from the product of coherent state operators) is absent.
Following the notation of \cite{3authors} we introduce a vector and two matrices
\begin{equation}
    e=\left[\begin{array}{c} 
    1\\
    \vdots\\
    1
    \end{array}\right]\in\mathbb{R}^{(x-1)}  \quad{\rm and}\quad
    v=\left[{r}^{(1)},\dots,{r}^{(x-1)}\right]\in\mathbb{R}^{2N\times(x-1)}
\end{equation}
and
\begin{equation}
    J=\left(\begin{array}{cccc} 
    0 & 1 &  \cdots & 1 \\
    -1 & 0 &  \cdots & 1 \\
    \vdots & \vdots &   & \vdots \\
    -1 & -1 &  \cdots & 0
    \end{array}\right)\in\mathbb{R}^{(x-1)\times(x-1)}.
\end{equation}
and write the higher purity
of a Gaussian density matrix with
correlation function $C$ as
\begin{eqnarray}
\label{eq:Tr-rho-power-x-2-app}
\Tr
\left[\rho_{C}^x\right]
&=& 
\frac{1}{(2\pi)^{N(x-1)}}
\int_{\mathbb{R}^{2N(x-1)}}
dv\,
e^{-\frac{1}{4}\mathrm{Tr}\left[v^TC v \right]
-\frac{1}{4}\left[e^T v^T\, C\, v\,e\right] 
+ \frac{i}{4}\mathrm{Tr}\left[Jv^T\Omega v \right]
}.
\end{eqnarray}
For $x=2$ (purity), the third term in the exponent drops out as then the matrix $J$ is $1\times 1$ and therefore vanishes. The first and second term in the exponent are in this case equal, the Gaussian integral over $v$ can be carried out, and we arrive at
the well-known expression of
$\Tr
\left[\rho_{C}^2\right]=
\det^{-\frac{1}{2}}C$ for the purity of a Gaussian state.
In a diagonal basis this says that 
$\Tr
\left[\rho_{C}^2\right]$ is the inverse product of the symplectic eigenvalues of the correlation matrix, and, hence, in particular, that purity is one if all the symplectic eigenvalues are one.

\subsection{Averaging over an ensemble of constrained Gausian pure states}
\label{sec:averaging}
We consider an ensemble of total pure Gaussian states.
The total correlation function for each element in the ensemble is thus
$SS^T$ where $S$ is a symplectic transformation, and the correlation function on a subsystem
$A$ is
$C_A=\Pi_ASS^\intercal\Pi_A^\intercal$
where $\Pi_A$ is the projection operator on subsystem $A$.

The ensemble is specified as the flat measure on $S$ as a real matrix constrained to be symplectic, \textit{i.e.} satisfying $\Omega=S\Omega S^T$ where $\Omega$ is the symplectic form, and that some set of marginals are fixed.
The first constraint is implemented by a matrix Fourier variable $B$ as $e^{\ii\Tr\left[B\left(\Omega-S\Omega S^T\right)\right]}$ where following 
\cite{5authors,3authors} $B$ is an antisymmetric imaginary (hence hermitian) matrix. The second set is specified by dividing $2N$-dimensional phase space into $L$ subspaces of dimensions $2n_l$ where $l=1,\ldots,L$ and $\sum_l n_l = N$ 
and $L$ positive symmetric matrices $\widehat{C}_l$. 
The constraints then read
$\widehat{C}_l=\Pi_l SS^\intercal\Pi_l^\intercal$ and are implemented with $L$ matrix Fourier variables as 
$e^{\sum_l -\ii\Tr\left[A_l\left(\widehat{C}_l- SS^\intercal\right)\right]}$
where following 
\cite{5authors,3authors} each $A_l$ is a symmetric real (hence hermitian) matrix.
In the application we are interested in each $\widehat{C}_l$ is further a diagonal positive matrix with repeated eigenvalues \textit{i.e}
$\widehat{C}_l=\oplus_{k\in l} \mu_k \mathbf{1}_2^{(k)}$ where $k$ counts the modes in block $l$. 
In the solution which we will eventually find $A_l$ will be purely imaginary so that it is in fact $-\ii A_l$ which is a real positive symmetric matrix.
We will use the notation $A=\oplus_l A_l$, hence $A$ is a symmetric block diagonal matrix.

Let now 
$\left\langle\Tr
\left[\rho_{C_A}^x\right]\right\rangle$ be the average purity or higher purity of the density matrix
on a subset $A$ specified by the correlation matrix $C_A$ in the ensemble parametrized by $S$.
The total integral over $S$ is~\cite{5authors} 
\begin{eqnarray}
\int dS e^{-\left\{\frac{1}{4}
\Tr
v^\intercal SS^T v + 
\frac{1}{4}
e^\intercal v^\intercal SS^T v e
+\Tr\left[BS(\ii\Omega)S^T\right]
  -\ii\sum_l \Tr\left[ A_l SS^T\right]\right\}}
  &=& \hbox{(Normalization)}\times\nonumber \\
  \det\left(\left(\frac{1}{4}v_A\left(\mathbf{1}_{x-1} +e\,e^\intercal\right)v_A^\intercal\right)\otimes\mathbf{1}_N + B\otimes (i\Omega)_N -\ii\sum_l A_l\otimes\mathbf{1}_N\right)^{-\frac{N}{2}} 
&&
\end{eqnarray}
The determinant can be simplified due to the tensor structure
and the total result (including convergence factors)
can be written as in
\cite{3authors}, Appendix A, eqs A.3-A.4
\begin{eqnarray}
\label{eq:Tr-rho-power-x-3-app}
\left\langle\Tr_A
\left[\rho_{C_A}^x\right]\right\rangle
&=& 
\frac{
\int {\rm d}P(A,B)\,
{\rm e}^{\Tr(\epsilon\id_{2N}-\ii A)\widehat{C}}
\int_{\mathbb{R}^{2N_A(x-1)}}
dv\,
D_2(A,B,v)^{-N}
\,
e^{\frac{i}{4}\mathrm{Tr}\left[Jv^T\Omega v \right]
}}
{
(2\pi)^{N_A(x-1)}
\int {\rm d}P(A,B)\,
{\rm e}^{\Tr(\epsilon\id_{2N}-\ii A)\widehat{C}}\,
D_1(A,B)^{-N}
}
\end{eqnarray}
where
\begin{eqnarray}
\label{eq:D_1-definition-app}
D_1(A,B)&=&
\det\left[
\epsilon\mathbf{1}_{2n}-\ii A+B\right]
\\
\label{eq:D_2-definition-app}
D_2(A,B,v)&=&
\det\left[\frac{1}{4}v_A\left(\mathbf{1}_{x-1} +e\,e^\intercal\right)v_A^\intercal
+\epsilon\mathbf{1}_{2n}-\ii A+B\right]
\end{eqnarray}
and the measure is~\footnote{\,A factor $\ii$ has been added in ${\rm e}^{\Tr\ii\Omega B}$, compare \cite{5authors}, eq.~49.}
\begin{eqnarray}
\label{eq:measure}
    {\rm d}P(A,B)&=&{\rm e}^{\Tr\ii\Omega B+\tilde{\epsilon}\Tr(\epsilon\id_{2N}-\ii A)^2+\tilde{\epsilon}\Tr B^2}{\rm d}A{\rm d}B.
\end{eqnarray}
The extra terms involving $\epsilon$ and $\tilde{\epsilon}$ specify the sense in which the Feynman-like Gaussian integrals with imaginary exponents should be taken, and it is of course conventional whether the factor ${\rm e}^{\Tr(\epsilon\id_{2N}-\ii A)\widehat{C}}$ should be included in the measure or not; here we follow the notation of \cite{3authors}.

\subsection{The stationary phase argument}
\label{sec:stationary-phase}
Using the evident relation
\begin{equation}
D_1(A,B)^{-N}=
{\rm e}^{-N
\Tr\log\left[
\epsilon\mathbf{1}_{2n}-\ii A+B\right]}
\end{equation}
we have formally the variational equations
\footnote{\,Those equations are not written out in \cite{3authors} or in \cite{5authors}, because therein immediately the symmetry-wise correct equations are stated, see below.}
\begin{eqnarray}
\label{eq:variationa-formal-A}
\frac{\delta}{\delta A}: -N
    \frac{-\ii}{
\epsilon\mathbf{1}_{2n}-\ii A+B} &=&
\ii \widehat{C}+
2\tilde{\epsilon}\ii
(\epsilon\id_{2N}-\ii A)
\\
\label{eq:variationa-formal-B}
\frac{\delta}{\delta B}: -N
    \frac{1}{
\epsilon\mathbf{1}_{2n}-\ii A+B} &=&
-\ii\Omega-
2\tilde{\epsilon} B
\end{eqnarray}
As discussed in \cite{5authors}, variation with respect to $A$ can only bring out the pieces corresponding to constraint matrix $\widehat{C}$, and variation with respect to $B$ only the antisymmetric pieces. Setting the regularization factor $\tilde{\epsilon}$ to zero this leads to the simpler variational equations
\begin{eqnarray}
\label{eq:variation-denominator-determinant-A}
\frac{N}{2}\left(\frac{1}{
\epsilon\mathbf{1}_{2n}-\ii A+B}+ \frac{1}{
\epsilon\mathbf{1}_{2n}-\ii A-B}\right)_{ij} &=&
\widehat{C}_{ij}
\\
\label{eq:variation-denominator-determinant-B}
\frac{N}{2}\left(\frac{1}{
\epsilon\mathbf{1}_{2n}-\ii A+B} 
- \frac{1}{
\epsilon\mathbf{1}_{2n}-\ii A-B}\right)
&=&
\ii\Omega
\end{eqnarray}
As written these are eqs.~A.10 and~A.11 in \cite{3authors}. 
If the only constraints are the block diagonal pieces, the first equation in above reduces to 
$
\frac{N}{2}\left(\frac{1}{
\epsilon\mathbf{1}_{2n}-\ii A+B}+ \frac{1}{
\epsilon\mathbf{1}_{2n}-\ii A-B}\right)_{jj} =
\widehat{C}_{jj}$.
Ignoring this block structure and
formally adding and subtracting and afterwards setting $\epsilon$ to zero gives
\begin{eqnarray}
\frac{1}{
-\ii A+B}
&=& \frac{1}{N}\left(\widehat{C} + \ii\Omega\right) 
\longrightarrow
-\ii A+B = N\frac{1}{\widehat{C} + \ii\Omega}
\\
\frac{1}{
-\ii A-B}
&=& \frac{1}{N}\left(\widehat{C} - \ii\Omega\right) 
\longrightarrow
-\ii A-B = N\frac{1}{ \widehat{C}-\ii\Omega}
\end{eqnarray}
Adding and subtracting one more time gives the variational solutions
\begin{eqnarray}
\label{eq:variation-solution-denominator-B}
B_0 &=& \frac{N}{2}\left(\frac{1}{ \widehat{C}+\ii\Omega}
-
\frac{1}{\widehat{C} - \ii\Omega}\right)
\\
\label{eq:variation-solution-denominator-A}
A_0 &=&
\frac{N}{-2\ii}\left(
\frac{1}{\widehat{C}+\ii\Omega}
+
\frac{1}{\widehat{C}-\ii\Omega}
\right)
\end{eqnarray}
These equations are here written
a little differently
than in
\cite{3authors}
eq.~A.14
\footnote{\,The difference is that the above 
\eqref{eq:variation-solution-denominator-B}
and
\eqref{eq:variation-solution-denominator-A}
depend on the symplectic form $\Omega$ but in \cite{3authors}
eq.~A.14
was quoted a result which depends on matrix $\hat{\tau}_2$; those differ by a factor $\ii$.
The results stated in 
\cite{3authors}
eq.~A.14
are 
\begin{eqnarray}\label{sad.sol}
B_0 &=& \frac{N}{2}\left[(\hat\tau_2-\widehat{C})^{-1}+(\hat\tau_2+\widehat{C})^{-1}\right] \nonumber \\
A_0 &=& \frac{N}{2\ii}\left[(\hat\tau_2-\widehat{C})^{-1}-(\hat\tau_2+\widehat{C})^{-1}\right] \nonumber
\end{eqnarray}
Translating from $\hat\tau_2$
to $\Omega$
it can be checked that this is the
same as
\eqref{eq:variation-solution-denominator-B}
and
\eqref{eq:variation-solution-denominator-A}.
}.
Note that
\begin{eqnarray}
\label{eq:a_0-and-B_0}
-\ii A_0+B_0
&=& 
\frac{N}{2}\left(
\frac{1}{\widehat{C}+\ii\Omega}
+
\frac{1}{\widehat{C}-\ii\Omega}
\right)
+
\frac{N}{2}\left(\frac{1}{ \widehat{C}+\ii\Omega}
-
\frac{1}{\widehat{C} - \ii\Omega}\right)
= N
\frac{1}{\widehat{C}+\ii\Omega}
\end{eqnarray}

\section{Case A and Case B, and about matrix equation for $\widetilde{B}$}
\label{sec:higher-fluctuations}
We want to do the stationary state analysis with the determinant $D_2(A,B)$, which for simplicity we will repeat here:
\begin{eqnarray}
\label{eq:D_2-statement}
D_2(A,B,v)&=&
\det\left[\frac{1}{4}v_A\left(\mathbf{1}_{x-1} +e\,e^\intercal\right)v_A^\intercal
+\epsilon\mathbf{1}_{2n}-\ii A+B\right]
\end{eqnarray}
We have to consider two different cases
\begin{description}
    \item[Case \textbf{A}:] 
The span of the vector $v$
for one replica
(the subsystem $A$) is included in the block structure of the constraint matrix $\widehat{C}$. This means that for every pair 
$(r_i,r_j)$ of quadrature coordinates in subsystem $A$ there is a constraint matrix element $\widehat{C}_{ij}$.
In the application to Hawking radiation this means that subsystem $A$ is included in one time interval (one epoch). The reason that the constraint matrix then includes all intra-epoch matrix elements is
that while the single-mode marginals are Hawking's thermal states, by Wald's result~\cite{Wald75} all those modes have zero mode-mode correlation.
    \item[Case \textbf{B}:]
The other cases.  
In the application to Hawking radiation this means that subsystem $A$ has contains modes from more than one time interval (more than one epoch).
\end{description}

It is useful start by writing out the following "reflection lemma".
\begin{lemma}
\label{lemma:reflection}
(reflection lemma)
Starting from the average higher purity, which is eq.~B.13 in \cite{3authors}, we extend the $v$ variables to all the modes
    
\begin{eqnarray}
\left\langle\Tr_A
\left[\rho_{C_A}^x\right]\right\rangle
&=& 
\Big\langle
\frac{1}{(2\pi)^{N(x-1)}}
\int_{\mathbb{R}^{2N(x-1)}}
{\rm d}^{2N_A(x-1)}\mathbf{v}\,
{\rm d}^{2(N-N_A)(x-1)}\mathbf{v}_c\,
e^{-\frac{1}{4}\mathrm{Tr}_{A^c}\left[
\mathbf{v}_c^\intercal
\mathbf{1}_{A^c} \mathbf{v}_c \right]
-\frac{1}{4}e^\intercal
\mathbf{v}_c^\intercal
\mathbf{1}_{A^c} 
\mathbf{v}_c e
}
\nonumber \\
&&
{\rm e}^{\frac{\ii}{4}\mathrm{Tr}_{A^c}\left[J\mathbf{v}_c^\intercal\Omega_{A^c} \mathbf{v}_c \right]
}
\,
e^{-\frac{1}{4}\mathrm{Tr}_A
\left[\mathbf{v}^\intercal 
C_A\mathbf{v} \right]
-\frac{1}{4}e^\intercal \mathbf{v}^\intercal\, C_A\, \mathbf{v} e 
}
\,
{\rm e}^{\frac{\ii}{4}\mathrm{Tr}_A\left[J\mathbf{v}^\intercal\Omega_A \mathbf{v} \right]
}\Big\rangle
\label{eq:Tr-rho-power-repeat-2}
\end{eqnarray}
In above $Ac$ is the complement of $A$ and 
$\mathbf{v}_c$
are the replicated variables in those directions.
They do not couple, and
the integral over the variables in each direction gives
by Eq. B43 in \cite{3authors}
\begin{equation}
\label{eq:one-dummy dimension}
\left\langle\Tr_{j\in A^c}
\left[{\mathbf{1}_j}^x\right]\right\rangle
=  
2^{x-1}
\det\left[\mathbf{1}
\otimes \left(\id_{x-1} +e\,e^\intercal\right)
- \ii\Omega \otimes J 
\right]^{-\frac{1}{2}} = 1.
\end{equation}
Substituting $C_A=\Pi_A S S^\intercal
\Pi_A^\intercal$
we can write
$\Tr_A\left[\mathbf{v}^\intercal C_A \mathbf{v}\right]$ 
as 
$\Tr_{A,A^c} \left[\mathbf{v}^\intercal SS^\intercal \mathbf{v}\right]$ because the variable $\mathbf{v}$ has no components in $A^c$, and similarly
$\Tr_{A^c}\left[\mathbf{v}_{c}^\intercal \mathbf{1}_{A^c} \mathbf{v}_{c}\right]$
as 
$\Tr_{A,A^c} \left[\mathbf{v}_c^\intercal
\mathbf{1} \mathbf{v}_c\right]$. 
Let now 
$\mathbf{u}=S^\intercal\mathbf{v}$
and
$\mathbf{u}_c=S^\intercal\mathbf{v}_c$. 
The change of variables from $(\mathbf{v},\mathbf{v}_c)$
to $(\mathbf{u},\mathbf{u}_c)$
has Jacobian one while 
${\rm e}^{\frac{\ii}{4}\mathrm{Tr}_{A^c}\left[J\mathbf{v}_c^\intercal\Omega_{A^c} \mathbf{v}_c
\right]}
{\rm e}^{\frac{\ii}{4}\mathrm{Tr}_{A}\left[J\mathbf{v}^\intercal\Omega_{A} \mathbf{v}
\right]}
$ is unchanged because 
$S^\intercal \Omega S = \Omega$.
Since 
$S^{-1}
(S^\intercal)^{-1}
=(-\Omega S^\intercal
\Omega)
(-\Omega S \Omega)
=\Omega^\intercal (S^\intercal S)\Omega$
we can move over the $SS^\intercal$ term to the $\mathbf{u}_c$
variables such that
(what has to hold for two complementary subsystems $A$ and $A^c$ that together make up a pure state):
\begin{eqnarray}
\left\langle\Tr_A
\left[\rho_{C_A}^x\right]\right\rangle
&=& 
\left\langle\Tr_{A^c}
\left[\rho_{C_{A^c}}^x\right]\right\rangle
\end{eqnarray}
\end{lemma}
\par\noindent
Taking the derivative with respect to $x$ at $x=1$ we have 
\begin{eqnarray}
\left\langle\Tr_A
\left[-\rho_{C_A}\log \rho_{C_A}\right]\right\rangle
&=& 
\left\langle\Tr_{A^c}
\left[-\rho_{C_{A^c}}\log\rho_{C_{A^c}} \right]\right\rangle
\end{eqnarray}
If the total state is divided up in two subsystems 
$A$ and $A^c$ the reduced density matrices of a total pure state 
on these two subsystems $\rho_{A}$ and $\rho_{A^c}$ have the same
von Neumann entropy, and this equality extends to the random pure state model modelled by a set of Gaussian integrations over auxiliary variables $\mathbf{v}$
and $\mathbf{v}_c$.

\subsection{Case A}
\label{sec:case-A}
In that case the conditions in the previous sections are fulfilled and $B$ shares the block structure of $A$. 
Consider one block of the constraint matrix $\widehat{C}_S$ with corresponding Fourier matrix $A_S$. By assumption all elements in $A_S$ exist (all pairwise elements $\widehat{C}_S$ exist as constraints) and the matrix 
 $\frac{1}{4}v_A\left(\mathbf{1}_{x-1} +e\,e^\intercal\right)v_A^\intercal$ has support in $A_S$. 

The starting point is then a generalization of 
\eqref{eq:variation-denominator-determinant-A}
and
\eqref{eq:variation-denominator-determinant-B}
(with the factor $\ii$ in front of $\Omega$)
which for completeness we write explicitly as
\begin{eqnarray}
\label{eq:variation-denominator-determinant-A-2}
\frac{N}{2}\left(\frac{1}{
\frac{1}{4}v_A\left(\mathbf{1}_{x-1} +e\,e^\intercal\right)v_A^\intercal+
\epsilon\mathbf{1}_{2n}-\ii A+B}+ \frac{1}{
\frac{1}{4}v_A\left(\mathbf{1}_{x-1} +e\,e^\intercal\right)v_A^\intercal+
\epsilon\mathbf{1}_{2n}-\ii A-B}\right)_{ij} && \nonumber \\
\qquad = \qquad\widehat{C}_{ij} && 
\\
\label{eq:variation-denominator-determinant-B-2}
\frac{N}{2}\left(\frac{1}{
\frac{1}{4}v_A\left(\mathbf{1}_{x-1} +e\,e^\intercal\right)v_A^\intercal+
\epsilon\mathbf{1}_{2n}-\ii A+B} 
- \frac{1}{
\frac{1}{4}v_A\left(\mathbf{1}_{x-1} +e\,e^\intercal\right)v_A^\intercal+
\epsilon\mathbf{1}_{2n}-\ii A-B}\right)_{ij}
&& \nonumber \\
\qquad = \qquad \ii \Omega_{ij} && 
\end{eqnarray}
Restricted to one block $S$ these are bona fide matrix equations. As discussed above these equations can hence be solved by linear combinations and inversion, and the solutions are
\begin{eqnarray}
\label{eq:solution-A-and-B-case-A}
B_S
&=&\frac{N}{2}\left(
\left[
\ii \Omega - \widehat{C}
\right]^{-1}_S
+
\left[
\ii \Omega + \widehat{C}
\right]^{-1}_S
\right)
\\
A_S
&=&\frac{N}{2\ii}\left(
\left[
\ii \Omega - \widehat{C}
\right]^{-1}_S
-
\left[
\ii \Omega + \widehat{C}
\right]^{-1}_S
\right)
-
\frac{\ii}{4}v_A\left(\mathbf{1}_{x-1} +e\,e^\intercal\right)v_A^\intercal
\end{eqnarray}
One can imagine the integration contour of the elements of $A$ in block $S$ to be deformed to pass through this new stationary point.
The stationary phase determinant is then, from this block,
\begin{equation}
\label{eq:det-case-A}
D^{(S)}_2(A_S,B_S,v)=
\det\left[\frac{1}{4}v_A\left(\mathbf{1}_{x-1} +e\,e^\intercal\right)v_A^\intercal
+\epsilon\mathbf{1}_{S}-\ii A_S+B_S\right]
=
\det\frac{N}
{\widehat{C}_S+\ii\Omega_S}
\end{equation}
which is the same result as \eqref{eq:a_0-and-B_0},
while the contribution to the pre-factor is
\begin{equation}
{\rm e}^{-\ii\Tr\left[ A_S\widehat{C}_S\right]
+\ii\Tr\left[B_S\Omega_S\right]}
=
{\rm e}^{N\mathrm{dim}(S)
}
\,\times\,
{\rm e}^{-\frac{1}{4}\Tr\left[ \widehat{C}_S
v_A\left(\mathbf{1}_{x-1} +e\,e^\intercal\right)v_A^\intercal
\right]
}
\end{equation}
For other blocks the contributions will be analogous to 
\eqref{eq:solution-A-and-B-case-A} but without the $v$-dependent term, and will thus cancel with the denominator.
Ignoring fluctuations in matrices $A$ and $B$ 
we can thus render \eqref{eq:Tr-rho-power-x-3-app} as
\begin{eqnarray}
\label{eq:Tr-rho-power-x-new-simple}
\left\langle\Tr_A
\left[\rho_{C_A}^x\right]\right\rangle
&=&
\frac{1}{(2\pi)^{N_A(x-1)}}
\int
{\rm d}v\,
{\rm e}^{-\frac{1}{4}\Tr\left[ \widehat{C}_S
v_A\left(\mathbf{1}_{x-1} +e\,e^\intercal\right)v_A^\intercal
\right]
}
e^{\frac{i}{4}\mathrm{Tr\left[Jv^T\Omega v \right]
}}
\end{eqnarray}
By \cite{3authors} eq.~B.20 this Gaussian
integral in the replica variables is
\begin{eqnarray}
\label{eq:Tr-rho-power-x-new-new-2}
\left\langle\Tr_A
\left[\rho_{C_A}^x\right]\right\rangle
&=& 
\det\left[
\Pi_A\widehat{C}_S\Pi_A^\intercal
\otimes \left(\id_{x-1} +e\,e^\intercal\right)
- \ii\Omega \otimes J 
\right]^{-\frac{1}{2}} 
\end{eqnarray}
where we have introduced the projection on subsystem $A$ because the $v$ variables have that effect.
Following the 
discussion in \cite{3authors}
Appendix~B.4 
\textit{The coherent state representation as a determinant in replica space}, eq.~B.19 and following, $\Pi_A\widehat{C}\Pi_A^\intercal$ can be diagonalized by a symplectic transformation and
has symplectic eigenvalues
$\left(\mu_1,\ldots,\mu_{N_A}\right)$.
The result is hence:
\begin{eqnarray}
\label{eq:Tr-rho-power-x-new-new-3}
\left\langle\Tr_A
\left[\rho_{C_A}^x\right]\right\rangle
&=& 
\prod_{j\in A}\frac{2^x}{(\mu_j+1)^x - (\mu_j-1)^x}
\end{eqnarray}
and by differentiation with respect to $x$ one can determine the average von Neumann entropy.

\subsection{Setup and difference between Case A and Case B}
In this case one block of 
the matrix Fourier variable $A$ does not contain the symmetric matrix  
$\frac{1}{4}v_A\left(\mathbf{1}_{x-1} +e\,e^\intercal\right)v_A^\intercal$.
Although one could think of more complicated ("mixed") situations, for simplicity I will suppose that subsystem $A$ contains $k$ (two or more) blocks of the constraint matrix $A$ completely, but that there are no constraints between subsystem $A$ and its complement.
For Hawking radiation this means that subsystem $A$ comprises two or more complete time intervals ('epochs').
The dimension of subsystem $A$ is $2N_A$ and a full symmetric matrix on this subsystem thus has $N_A(2N_A+1)$ elements. Assume that the dimensions of
the blocks in subsystem $A$ are $d_1,\ldots,d_k$ such that the parts of matrix $A$ contained in subsystem $A$ has $m_A=\frac{d_1(d_1+1)}{2}+\ldots+\frac{d_k(d_k+1)}{2}$ elements.
The difference to case A is then 
that $m_A<N_A(2N_A+1)$
and
\eqref{eq:variation-denominator-determinant-A-2}
is not a bona fide matrix equation. It is only a system of $m_A$ (nonlinear) equations in $m_A$ variables.

On the other hand, if the elements of matrix $A$ are assumed known constants,
\eqref{eq:variation-denominator-determinant-B}
or
\eqref{eq:variation-denominator-determinant-B-2} remain bona fide matrix equations 
for a matrix $B$.
Introducing the short-hand 
$Q_S=\frac{1}{4}v_A\left(\mathbf{1}_{x-1} +
e\,e^\intercal\right)v_A^\intercal$, 
and $A_l$
for the matrix $A$ in the $l$'th sub-block, we assume that
$Q_S-i\sum_{l=1}^k A_l$ 
with a regularizer proportional to $\epsilon$ is invertible, has a well-defined square root, and use it to define two other matrices $\widetilde{B}$ and 
$D$:
\begin{eqnarray} \widetilde{B} &=& \left(Q_s-\ii\sum_l A_l\right)^{-\frac{1}{2}}B \left(Q_s-\ii\sum_l A_l\right)^{-\frac{1}{2}} 
\\
D &=& \left(Q_s-\ii\sum_l A_l\right)^{\frac{1}{2}}(\ii\Omega) \left(Q_s-\ii\sum_l A_l\right)^{\frac{1}{2}}
\end{eqnarray}
The relations \eqref{eq:variation-denominator-determinant-B}
and
\eqref{eq:variation-denominator-determinant-B-2}
can then we written 
\begin{equation}
\label{eq:repeat-B-tilde-and-D}
\mathbf{1}_{2N}-\widetilde{B}^2=-N\widetilde{B}D^{-1}
= -ND^{-1}\widetilde{B}.
\end{equation}

The matrix $D$ has a set of right and left eigenvectors $\ket{n}$
and $\bra{n}$
with non-zero eigenvalues $\lambda^{(D)}_n$. If the solution for $A$ is purely imaginary (as was the case above), $D$ is a hermitian matrix and all the $\lambda^{(D)}_n$ are real, 
and 
$\bra{n}=\ket{n}^{\dagger}$. In the more general case the eigenvalues are not real, and 
$\bra{n}$
and $\ket{n}$
are not so simply related, but are still mutually orthogonal, \textit{i.e.} $(n,m)=\mathbf{1}_{n,m}$.
In either case, in the diagonal basis $D$ can be written
\begin{equation}
    D = \sum_n \lambda^{(D)}_n \ket{n}\bra{n}
\end{equation}
The two matrices $\widetilde{B}$ and $D$ 
commute, and 
$\widetilde{B}$ is therefore also diagonalisable in the same basis as $D$. This gives, for each eigendirection $n$,
\begin{equation}
\label{eq:eigenvalues-B-tilde}
\lambda_n^{(\widetilde{B})}
= \frac{N}{2}(\lambda_n^{(D)})^{-1}
\pm 
\sqrt{1+
\frac{N^2}{4}(\lambda_n^{(D)})^{-2}}
\qquad
\widetilde{B}
= \sum_n \lambda_n^{(\widetilde{B})} \ket{n}\bra{n}
\end{equation}
We state a \textit{sign lemma}:
\begin{lemma}
\label{lemma:the-signs}
Eq.~\eqref{eq:repeat-B-tilde-and-D} has $2^{2N_A}$ solutions for $\widetilde{B}$, each of them given by the combinations of the signs in the square roots in \eqref{eq:eigenvalues-B-tilde}, one for each dimension of subsystem $A$.  \end{lemma}
\subsection{The matrices $D$ and $\widetilde{B}$ and the paired signs }
The matrix $D$ is anti-symmetric by construction. 
In the following discussion I will arrive at the conclusion  
(Lemma~\ref{theorem:the-paired-signs}) that the signs must come in pairs where half are positive 
and half are negative
as otherwise $\widetilde{B}$ (and $B$) will not be anti-symmetric.
Furthermore,
likely only one choice of the signs is possible, to match the constraints involving $\widehat{C}$.
If, in fact, the choice of signs would not be unique,
what would have to be 
evaluated would be the "weights"
\begin{equation}
\label{eq:f-n-def}
{\rm e}^{-N f_n(v)} \equiv \det\left(Q_S(v) -\ii\sum_l A_l+B^{(n)}\right)^{-N} =\quad {\rm e}^{-N\Tr\log\left[Q_S(v) -\ii\sum_l A_l +B^{(n)}\right]}
\end{equation}
where $n$ in $f_n(v)$ and $B^{(n)}$ would label the different choices of the signs, and where I have introduced the dependence on $v$ which enters in $Q_S(v)$.
This would be a combinatorial optimization problem, and hence is in general not an easy task. 

We now use the notation
$C=Q+\sum_l(-\ii A_l)$. The matrix $D$ from \cite{5authors}, is in terms of $C$ $D=C^{\frac{1}{2}}(\ii\Omega)C^{\frac{1}{2}}$. Its secular equation is
$\det(\lambda\mathbf{1} - C^{\frac{1}{2}}(\ii\Omega)C^{\frac{1}{2}})=0$. Since a determinant is invariant under transposition of the matrix, if $\lambda$ is an eigenvalue, so is $-\lambda$. Consider the two corresponding eigenvectors $\ket{\lambda,+}$ and $\ket{\lambda,-}$ that satisfy
\begin{eqnarray}
 C^{\frac{1}{2}}(\ii\Omega)C^{\frac{1}{2}}  \ket{\lambda,+} &=& \lambda  \ket{\lambda,+} \\
 C^{\frac{1}{2}}(\ii\Omega)C^{\frac{1}{2}}  \ket{\lambda,-} &=& -\lambda  \ket{\lambda,-} 
\end{eqnarray}
Taking the complex conjugate of the second equation we have
\begin{equation}
    C^{\frac{1}{2}}(\ii\Omega)C^{\frac{1}{2}}  \left(\ket{\lambda,-}\right)^* = \lambda  \left(\ket{\lambda,-}\right)^* 
\end{equation}
Hence $\left(\ket{\lambda,-}\right)^* = \ket{\lambda,+}$. 
We introduce the real basis of the block as
$u_{\lambda}=\Re\{\ket{\lambda,+}\}$
and $v_{\lambda}=\Im\{\ket{\lambda,+}\}$.
On the subspace spanned by 
$u_{\lambda},v_{\lambda}$
$D$ acts as $-\ii\lambda\Omega$ using the definition of $\Omega$ as 
$\left(\begin{array}{lr} 0 & -1 \\ 1 & 0 \end{array}\right)$. We can write $D$ as
\begin{equation}
    D = \sum_n \lambda_n 
    \left(\ket{n,+}\bra{n,+}-
    \ket{n,-}\bra{n,-}\right)
\end{equation}
and the transpose of $D$ is
\begin{eqnarray}
    D^\intercal &=& \sum_n \lambda_n 
    \left(\ket{n,+}\bra{n,+}-
    \ket{n,-}\bra{n,-}\right)^\intercal \nonumber \\
    &=& \sum_n \lambda_n 
    \left(\ket{n,-}\bra{n,-}-
    \ket{n,+}\bra{n,+}\right) = - D
\end{eqnarray}
$D$ is hence always antisymmetric.
According to \eqref{eq:eigenvalues-B-tilde},
for the eigenvalues of matrix $\widetilde{B}$
we have 
\begin{eqnarray}
\lambda_{k,+}^{(\widetilde{B})}
    = \frac{N}{2}\frac{1}{\lambda_k}
    + s_{k,+}\sqrt{1+\frac{N^2}{4}\lambda_k^{-2}} \\
\lambda_{k,-}^{(\widetilde{B})}
    = -\frac{N}{2}\frac{1}{\lambda_k}
    + s_{k,-}\sqrt{1+\frac{N^2}{4}\lambda_k^{-2}}     
\end{eqnarray}
where $s_{k,\pm}$ are the two possible signs of the square root for each of the two eigenvalues. Using the same as above
\begin{eqnarray}
\widetilde{B} &=& \frac{1}{2}\sum_k
    \frac{N}{\lambda_k}
\left(\ket{k,+}\bra{k,+}-
    \ket{k,-}\bra{k,-}\right)    
+
\sqrt{1+\frac{N^2}{4}\lambda_k^{-2}}
\Big[
s_{k,+}
\ket{k,+}\bra{k,+}
\nonumber \\
&&
+s_{k,-}
    \ket{k,-}\bra{k,-}
\Big]\nonumber\\
&=&
\sum_k
\left(
\frac{N}{\lambda_k}
+ \frac{s_{k,+}-s_{k,-}}{2} 
\sqrt{1+\frac{N^2}{4}\lambda_k^{-2}}
\right)
\left(\ket{k,+}\bra{k,+}-
    \ket{k,-}\bra{k,-}\right)
\nonumber \\
&&\qquad 
+ 
\frac{s_{k,+}+s_{k,-}}{2} 
\sqrt{1+\frac{N^2}{4}\lambda_k^{-2}}
\left(\ket{k,+}\bra{k,+}+
    \ket{k,-}\bra{k,-}\right)
\end{eqnarray}
We recall that $\ket{k,\pm}$ have been defined as the right eigenvectors of $N = C^{\frac{1}{2}} (i\Omega) C^{\frac{1}{2}}$. It follows that $\overline{\ket{k,-}} = \ket{k,+}$ [complex conjugation]
and therefore
$\left(\ket{k,-}\bra{k,-}\right)^T = \ket{k,+}\bra{k,+}$.
The expression in the last line of above is therefore symmetric. Hence 
$\widetilde{B}$ is only antisymmetric if for each $k$ the two signs are opposite \textit{i.e.} $s_{k,+}=-s_{k,-}\equiv s_k$.
We state this as
\begin{lemma}
\label{theorem:the-paired-signs}
The solutions to $\mathbf{1}-\widetilde{B}^2 = -N\widetilde{B}D^{-1}$
which respect anti-symmetry of $\widetilde{B}$
have signs $s_k$ that come in pairs, and the matrix can be written
\begin{eqnarray}
\label{eq:B-tilde-Lemma-3}
\widetilde{B} &=& 
\sum_{k}
\left(
\frac{N}{2\lambda_k}
+s_k \sqrt{1+\frac{N^2}{4\lambda_k^2}}\right)
\left(\ket{k,+}\bra{k,+}-
    \ket{k,-}\bra{k,-}\right)\,,
\end{eqnarray}
where $\ket{k,\pm}$ are the eigenvectors of $D=C^{\frac{1}{2}}(\ii\Omega)C^{\frac{1}{2}}$ with eigenvalues $\pm\lambda_k$. 
\end{lemma}
\noindent
Since $(\ket{k,+}\bra{k,+})^\intercal = \ket{k,-}\bra{k,-}$ it follows that $\widetilde{B}$ is anti-symmetric.
Note that the scaling of $\lambda_k$ should be order $N$, in comparison with Case A.
For the matrix $B=C^{\frac{1}{2}} \widetilde{B} C^{\frac{1}{2}}$ we have
\begin{eqnarray}
\label{eq:B-reduced-with-s_k}
B
&=& 
\sum_k
\left(
\frac{N}{2\lambda_k}
+s_k \sqrt{1+\frac{N^2}{4\lambda_k^2}}\right)
\left(C^{\frac{1}{2}}\ket{k,+}\bra{k,+}C^{\frac{1}{2}}-
    C^{\frac{1}{2}}\ket{k,-}\bra{k,-}C^{\frac{1}{2}}\right)
\end{eqnarray}
Since $C^{\frac{1}{2}}$ is symmetric it follows that $B$ is anti-symmetric.
The second variational equation is
\begin{eqnarray}
\label{eq:A-submatrix-l-repeat}
N
\Pi_l\left[C^{-\frac{1}{2}}\left(\frac{1}{\mathbf{1}-\widetilde{B}^2}
\right)
C^{-\frac{1}{2}}
\right]
\Pi_l^\intercal  = \widehat{C}^{(l)}
\end{eqnarray}
and use  
$\left(\mathbf{1}-\widetilde{B}^2\right)^{-1}=-\frac{1}{N}\widetilde{B}^{-1}D$.
These two matrices commute and the product
has eigenvalues that come in equal pairs
\begin{eqnarray}
\lambda_{k,+}^{(\widetilde{B}^{-1}D)}
&=& 
\lambda_{k,-}^{(\widetilde{B}^{-1}D)} =
- \frac{N}{2}
+ s_k \sqrt{\lambda_k^2 + \frac{N^2}{4}} 
\end{eqnarray}
so that
\begin{eqnarray}
\label{eq:B-tilde-times-D-simplified}
-\frac{1}{N}\widetilde{B}^{-1}D &=& 
\sum_{k}
\left(
\frac{1}{2}
-s_k \sqrt{\frac{\lambda_k^2}{N^2}+\frac{1}{4}}\right)
\left(\ket{k,+}\bra{k,+}+
    \ket{k,-}\bra{k,-}\right)
\end{eqnarray}
Since $(|k,+><k,+|)^\intercal = |k,-><k,-|$ this is a symmetric matrix~\footnote{\,A conclusion which also follows from $\widetilde{B}^{-1}$ and $D$ are commuting anti-symmetric matrices.}.
The matrix is positive if and only all the signs $s_k$ are negative.

\subsection{Eigenspaces}
With $\ket{k,\pm}$ and $\bra{k,\pm}$ defined above as eigenvectors of
the Hermitian matrix $A=C^{\frac{1}{2}}(\ii\Omega)C^{\frac{1}{2}}$ they define a basis.
Therefore
\begin{equation}
A = U \Lambda U^{\dagger}
\end{equation}
where $U$ is a unitary matrix, with special structure, since $A$ is purely imaginary and anti-symmetric.
On the other hand we have $S C S^T =D$ where $S$ is symplectic and $D$ is diagonal with repeated entries $\lambda_k$ (symplectic eigenvalues).
Let 
\begin{equation}
    W=\hbox{diag}\left\{W_k\right\}\qquad W_k = \frac{1}{\sqrt{2}}\left(\begin{array}{lr} 1 & 1 \\ \ii & -\ii \end{array}\right) 
\end{equation}
Then
\begin{lemma}
The relation between $U$ and $S$ is
\begin{equation}
    U = C^{\frac{1}{2}}S^\intercal D^{-\frac{1}{2}}W
\end{equation}
\end{lemma}
\noindent
Proof: by insertion and using $\ii\Omega = S^\intercal(\ii\Omega)S$ we reduce $U^{\dagger} A U$ to $W^{\dagger} D^{\frac{1}{2}} (\ii\Omega) D^{\frac{1}{2}} W$. Since $\ii\Omega$ and $W$ are block diagonal this reduces to 
$\oplus_k\lambda_k W_k^{\dagger}  (\ii\Omega)_k W_k$
and by direct multiplication of the matrices one sees that this equals
$\oplus_k\lambda_k \left(\begin{array}{lr} 1 & 0 \\ 0 & -1 \end{array}\right)_k$.
The inverse and and hermitian conjugate of $U$ are
$U^{-1} =
W^{-1}
D^{\frac{1}{2}}
S^{-T} 
C^{-\frac{1}{2}}$
and
$U^{\dagger} =
W^{\dagger}
D^{-\frac{1}{2}}
S 
C^{\frac{1}{2}}$, where
$W^{\dagger}=W^{-1}$. The remaining combination is 
$D^{\frac{1}{2}}
S^{-T} 
C^{-\frac{1}{2}}=
D^{\frac{1}{2}}
S^{-T} 
C^{-1}
S^{-1}
S 
C^{\frac{1}{2}}
= 
D^{-\frac{1}{2}}
S 
C^{\frac{1}{2}}
$, hence $U$ is unitary.

\begin{lemma}
\label{lemma:relation-eigenvectors-and-directions}
Let $e_{2k-1}$ and $e_{2k}$ be the two unit vectors defining the $k$'th symplectic diagonalization of $C$. Then 
\begin{equation}
\ket{k,\pm} = \frac{1}{\sqrt{2\lambda_k}}
C^{\frac{1}{2}}S^\intercal \left(e_{2k-1}\pm\ii e_{2k}\right)
\end{equation}
\end{lemma}
\noindent
Proof: To compute the eigenvalue consider
$A \frac{1}{\sqrt{2\lambda_k}}
C^{\frac{1}{2}}S^\intercal \left(e_{2k-1}\pm\ii e_{2k}\right)$ which can be written
$\frac{1}{\sqrt{2\lambda_k}}
C^{\frac{1}{2}} (\ii\Omega)
S^{-1} S
C S^\intercal\left(e_{2k-1}\pm\ii e_{2k}\right)$
Using $S
C S^\intercal $=$D$ and the commutation of the symplectic transformation with the symplectic form this is
$\frac{\lambda_k}{\sqrt{2\lambda_k}}
C^{\frac{1}{2}} S^\intercal
\left[\ii\Omega)
\left(e_{2k-1}\pm\ii e_{2k}\right)\right]$.
A direct multiplication of the matrix and vector in brackets gives that it is
$\pm\left(e_{2k-1}\pm\ii e_{2k}\right)$. Hence $\ket{k,+}$ and $\ket{k,-}$ as stated are proportional to eigenvectors of $A$ with eigenvalues respectively $+\lambda_k$ and $-\lambda_k$. The length of the eigenvector is given by
\begin{eqnarray}
    |\ket{k,\pm}|^2 &=&
\frac{1}{2\lambda_k}
\left(\left(e_{2k-1}\mp\ii e_{2k}\right),
\left[S
C S^\intercal\right]\left(e_{2k-1}\pm\ii e_{2k}\right)\right) = 1
\end{eqnarray}
\begin{lemma}
\label{lemma:simplifying-relations}
The above relations allow to express the relations derived earlier in terms of eigenvectors $\ket{k,\pm}$ of $A$ as 2-by-2 matrices in the directions $(e_{2k-1},e_{2k})$.
We have
\begin{eqnarray}
C^{\frac{1}{2}}
   \left[\ket{k,+}\bra{k,+}-\ket{k,-}\bra{k,-}\right] C^{\frac{1}{2}} &=&
\frac{1}{2\lambda_k}
   \big[C S^\intercal
\left(e_{2k-1}+\ii e_{2k}\right)
\left(e_{2k-1}-\ii e_{2k}\right)^\intercal S C \nonumber \\
&\qquad
-
C S^\intercal
\left(e_{2k-1}-\ii e_{2k}\right)
\left(e_{2k-1}+\ii e_{2k}\right)^\intercal S C\big] \nonumber \\
&=&\lambda_k S^{-1} 
\left(\begin{array}{lr} 0 & -\ii \\ \ii & 0 \end{array}\right)_k S^{-\intercal} \nonumber \\ 
&=& \lambda_k
(\ii\Omega) \left[\,S^\intercal 
\left(\ii\Omega\right)_k S\right] (\ii\Omega)
\end{eqnarray}
and
\begin{eqnarray}
C^{-\frac{1}{2}}
   \left[\ket{k,+}\bra{k,+}+\ket{k,-}\bra{k,-}\right] C^{-\frac{1}{2}} &=&
\frac{1}{2\lambda_k}
   \big[S^\intercal
\left(e_{2k-1}+\ii e_{2k}\right)
\left(e_{2k-1}-\ii e_{2k}\right)^\intercal S \nonumber \\
&&\qquad
+
S^\intercal
\left(e_{2k-1}-\ii e_{2k}\right)
\left(e_{2k-1}+\ii e_{2k}\right)^\intercal S \big] \nonumber \\
&& = 
\frac{1}{\lambda_k}
S^\intercal \,\mathbf{1}_2^{(k)} S
\end{eqnarray}
\end{lemma}
\noindent
Using one further assumption, which will be motivated later,
this then leads to the following results for the matrices $B$ and 
$\frac{1}{2}\left(\frac{1}{C+B}+\frac{1}{C-B}\right)$:
\begin{lemma}
\label{lemma:simplifying-relations-B-and-combination}
Using \eqref{eq:B-reduced-with-s_k}
with all signs $s_k=-1$
and Lemma~\ref{lemma:simplifying-relations}
we have
\begin{eqnarray}
B
&=& 
\sum_k
\left(
\frac{N}{2\lambda_k}
- \sqrt{1+\frac{N^2}{4\lambda_k^2}}\right)
\lambda_k
(\ii\Omega) \left[\,S^\intercal 
\left(\ii\Omega\right)_k S\right] (\ii\Omega) \nonumber \\
&=&
-N^{-1}
(\ii\Omega) \left[\,S^\intercal 
\left(\ii\Omega D\frac{1}{D'}\right) S\right] (\ii\Omega)
=
-N^{-1}
S^{-1} 
\left(\ii\Omega D\frac{1}{D'}\right) S^{-\intercal}
\end{eqnarray}
where $D=\mathrm{diag}(\lambda_k)$
and $D'=\mathrm{diag}(\frac{1}{2\lambda_k}+\sqrt{\frac{1}{N^2}+\frac{1}{4\lambda_k^2}})$.
Similarly
using 
\eqref{eq:B-tilde-times-D-simplified} with all signs $s_k=-1$ and 
Lemma~\ref{lemma:simplifying-relations} we have
\begin{eqnarray}
\frac{1}{2}\left(\frac{1}{C+B}+\frac{1}{C-B}\right)
&=&
\left[C^{-\frac{1}{2}}\left(\frac{1}{\mathbf{1}-\widetilde{B}^2}
\right)
C^{-\frac{1}{2}}
\right]
\nonumber \\ 
&=& 
\sum_{k}
\left(
\frac{1}{2}
+\sqrt{\frac{\lambda_k^2}{N^2}+\frac{1}{4}}\right)
\frac{1}{\lambda_k}
S^\intercal \,\mathbf{1}_2^{(k)} S
\nonumber \\
&=& 
S^\intercal D' S
\end{eqnarray}
\end{lemma}

\subsection{The unperturbed problem and Case A}
\label{sec:unperturbed-problem-case-A}
We now assume that $Q=0$ such that $C=\ii\sum_l A_l$. Since each of the $A_l$ is block diagonal all the eigenvectors of $C^{\frac{1}{2}}(\ii\Omega)C^{\frac{1}{2}}$ must lie inside one block. The second variational equation
\label{eq:A-submatrix-l-repeat}
can using the result of 
Eq.~\ref{eq:B-tilde-times-D-simplified} and
Lemma~\ref{lemma:simplifying-relations}
be rewritten
\begin{eqnarray}
\label{eq:A-submatrix-l-simplified}
N
\sum_{k\in l}
\left(
\frac{1}{2}
-s_k \sqrt{\frac{\lambda_k^2}{N^2}+\frac{1}{4}}\right)
\frac{1}{\lambda_k}
S^\intercal \,\mathbf{1}_2^{(k)} S
&=& \widehat{C}^{(l)}
\end{eqnarray}
Since $\widehat{C}$
is diagonal with repeated eigenvalues $\mu_k$
the natural solution \footnote{\,Which does not exclude that there could be other solutions for other choices of the signs $s_k$.} is to take all $s_k=-1$, the symplectic transformation $S=\mathbf{1}$
and the eigenvalues related by
\begin{equation}
\label{eq:eigenvalue-relation-0}
N\left(\frac{1}{2}
+\sqrt{\frac{\lambda_k^2}{N^2}+\frac{1}{4}}\right)
\frac{1}{\lambda_k}=\mu_k
\end{equation}
This is solved by
\begin{equation}
\label{eq:unperturbed-solution}
\lambda_k = N \frac{\mu_k}{\mu_k^2-1}
\end{equation}
A solution with $S=\mathbf{1}$ means 
$C=D$ (a diagonal matrix).
Hence
\begin{equation}
-\ii A^{(0)}_l = N \times \hbox{block-diag}\left(\frac{\mu_k}{\mu_k^2-1}\mathbf{1}_2^{(k)}\right)\quad\hbox{(unperturbed problem)}
\end{equation}
Using \eqref{eq:B-reduced-with-s_k}
and again
Lemma~\ref{lemma:simplifying-relations}
we have for the matrix $B$
\begin{eqnarray}
B^{(0)}
&=& 
N \times 
\hbox{block-diag}
\left(
\frac{-1}{\mu_k^2-1}
\left(\ii\Omega\right)_k\right)
\quad\hbox{(unperturbed problem)}
\end{eqnarray}
Both matrices $-\ii A^{(0)}_l$ and $B^{(0)}$ are large as $N$. 
Furthermore, this solution essentially extends to 'Case A', as the relation 
\eqref{eq:A-submatrix-l-simplified}
holds also if the left hand side is the $l$'th block of
the matrix 
$C$, which, if $Q$ is block diagonal, equals
$\oplus_l \left(Q_l -\ii A_l\right)$. 
In that case it is
$C$ which becomes
$N\oplus_{k}\frac{\mu_k}{\mu_k^2-1}\mathbf{1}_2^{(k)}$,
and
$-\ii A_l =
N \oplus_{k\in l}\frac{\mu_k}{\mu_k^2-1}\mathbf{1}_2^{(k)}
- Q_l
$.

\section{An approximate calculation}
\label{sec:approximate-calculation}
\subsection{Purity ($x=2$) and a matrix functional formulation}
For purity
the four defining equations of the problem are
\begin{eqnarray}
\label{eq:D-definition-new}
D &=& S C S^T\\
\label{eq:C-definition-new}
C&=&-\ii\sum_l A_l +\frac{1}{2}\mathbf{r}\mathbf{r}^T\\
\label{eq:Z-definition-new}
Z &=& S^T f(D) S\\
f(x) &=& N\left(\frac{1}{2x}
+ \sqrt{\frac{1}{N^2}+\frac{1}{4x^2}} \right)\\
\label{eq:constrain-equation-C-hat}
\Pi_l Z \Pi_l &=& \widehat{C}_l
\end{eqnarray}
where the matrices $\{\widehat{C}_l\}_{l=1}^L$
and the vector $\mathbf{r}$ are the data, and the matrices $\{-\ii A_l\}_{l=1}^L$ 
are the variables.
Based on
\eqref{eq:B-tilde-times-D-simplified}
with all signs $s_k$
negative and on Lemma~\ref{lemma:simplifying-relations},
we can rewrite
\eqref{eq:Z-definition-new} as a matrix equation
\begin{eqnarray}
\label{eq:Z-definition-new-matrix}
Z &=& C^{-\frac{1}{2}} 
|A| f(|A|) 
C^{-\frac{1}{2}}
\qquad A =C^{\frac{1}{2}}(\ii\Omega)C^{\frac{1}{2}}
\end{eqnarray}
This is clear as $\ket{k,\pm}$ has been defined as a basis for the Hermitian operator $A$, and  $|A|=\sqrt{A^2}$ and 
$f(|A|)$ can be defined by spectral calculus starting from $A$.
In this formulation it is convenient to introduce a new one-dimensional function which for small values of its argument is almost constant
\begin{equation}
g(x) = x f(x) = \frac{N}{2}+\sqrt{\frac{N^2}{4}+x^2}
\approx N
\qquad g'(x)=\frac{x}{\sqrt{\frac{N^2}{4}+x^2}}
\end{equation}
such that the defining relation alternatively reads
\begin{eqnarray}
\label{eq:Z-definition-new-matrix-2}
Z &=& C^{-\frac{1}{2}} \,
g(|A|) \,
C^{-\frac{1}{2}}
\approx N C^{-1}
\end{eqnarray}
This approximate equality simplifies the discussion considerably.

\subsection{The approximation: $g(x)=N$}
We first note that when with no coupling between blocks ('Case A') the 
obvious solution on this level of approximation is
\begin{equation}
\label{eq:starting-approximation}
\lambda_k 
\hbox{(eigenvalue of $C$)}
\approx N \mu_k^{-1}
\hbox{(inverse eigenvalue of $\widehat{C}$)}
\end{equation}
This is indeed the solution of 
\eqref{eq:unperturbed-solution}
when $\mu_k \gg 1$ which is the case for highly populated modes in the Hawking radiation problem. The approximate theory is hence not accurate when including modes of frequency
some fraction of the
Hawking temperature and above. 
The sense in which this is a serious modification to the physical process of black hole evaporation was discussed above in 
Section~\ref{sec:Gaussian-states}.

To solve when there are couplings between blocks ('Case B') we write
\begin{eqnarray}
C &=& 
\sum_l \tilde{X}_l 
+ \frac{1}{2}
\mathbf{r} \mathbf{r}^T
\end{eqnarray}
and use the Sherman–Morrison formula (rank-1 resolvent update)
\begin{eqnarray}
\left[C^{-1}\right]_{ll'} &=& 
\tilde{X}_l^{-1}\mathbf{1}_{ll'} 
- 
\left[\frac{1}{2}
\tilde{X}_l^{-1}\mathbf{r}_l
\mathbf{r}_{l'}^T\tilde{X}_{l'}^{-1}\right] 
\frac{1}{1+\frac{1}{2}
\sum_l (\mathbf{r}_l,\tilde{X}_l^{-1}\mathbf{r}_l)}
\end{eqnarray}
The equations to solve are then
\begin{eqnarray}
\label{eq:constraint-to-solve-l}
\widehat{C}_{l} &=&
N
\tilde{X}_l^{-1} 
- 
N\left[\frac{1}{2}
\tilde{X}_l^{-1}\mathbf{r}_l
\mathbf{r}_{l}^T\tilde{X}_{l}^{-1}\right] 
\frac{1}{1+\frac{1}{2}
\sum_l (\mathbf{r}_l,\tilde{X}_l^{-1}\mathbf{r}_l)}
\end{eqnarray}
By taking the matrix element on both sides we have
a constraint on the solution
\begin{eqnarray}
(\mathbf{r}_l,\widehat{C}_{l}\mathbf{r}_l) &=&
N
(\mathbf{r}_l,\tilde{X}_l^{-1}\mathbf{r}_l) 
- 
N\frac{1}{2\alpha}
(\mathbf{r}_l,\tilde{X}_l^{-1}\mathbf{r}_l)^2
\qquad
\alpha\equiv
1+\frac{1}{2}
\sum_l (\mathbf{r}_l,\tilde{X}_l^{-1}\mathbf{r}_l)
\end{eqnarray}
If $\alpha$ is taken an external parameter this is solved 
in each block $l$ by 
\begin{equation}
\label{eq:alpha-solution}
 (\mathbf{r}_l,\tilde{X}_l^{-1}\mathbf{r}_l)
=
\alpha-\sqrt{\alpha^2 -\frac{2\alpha}{N}
(\mathbf{r}_l,\widehat{C}_{l}\mathbf{r}_l)}
\end{equation}
which determines $\alpha$ as the solution of
\begin{equation}
2\left(\alpha-1\right)
=L\alpha
-
\sum_{l=1}^L
\sqrt{\alpha^2 -\frac{2\alpha}{N}
(\mathbf{r}_l,\widehat{C}_{l}\mathbf{r}_l)}
\end{equation}
If it is enough to expand the square root to first order we have 
\begin{equation}
\label{eq:approximate-alpha}
\alpha\approx
1+\frac{1}{2N}
\sum_{l=1}^L
(\mathbf{r}_l,\widehat{C}_{l}\mathbf{r}_l)
\end{equation}
in which case the equations to satisfy (compare \eqref{eq:constraint-to-solve-l}) are
\begin{eqnarray}
\label{eq:constraint-to-solve-l-simplified}
\frac{1}{N}\widehat{C}_{l} &=&
\tilde{X}_l^{-1} 
- 
\frac{1}{2\alpha}
\tilde{X}_l^{-1}\mathbf{r}_l
\mathbf{r}_{l}^T\tilde{X}_{l}^{-1}
\end{eqnarray}
\begin{lemma}
Eq~\eqref{eq:constraint-to-solve-l-simplified} can be solved for as
\begin{eqnarray}
\label{eq:constraint-equation-solution}
\tilde{X}_l  &=&
N\widehat{C}_{l}^{-1}
- 
\frac{1}{2\alpha\gamma}\mathbf{r}_l
\mathbf{r}_{l}^T
\qquad\gamma=\left(1+\sqrt{1-\frac{2}{\alpha N}
(\mathbf{r}_{l},\widehat{C}_{l}\mathbf{r}_{l})}\right)/2
\approx 1
\end{eqnarray}
\end{lemma}
\noindent
\textit{Proof}: If the equality holds we have
\begin{eqnarray}
\tilde{X}_l^{-1}  &=&
\left(
N\widehat{C}_{l}^{-1}
- 
\frac{1}{2\alpha\gamma}\mathbf{r}_l
\mathbf{r}_{l}^T
\right)^{-1}
\end{eqnarray}
where the right-hand side is a rank-1 perturbation of the matrix inverse. Hence by the Sherman–Morrison formula
\begin{eqnarray}
\tilde{X}_l^{-1}  &=&
\frac{1}{N}\widehat{C}_{l}
+ \frac{1}{N^2}
\widehat{C}_{l}
\frac{1}{2\alpha\gamma\gamma'}\mathbf{r}_l
\mathbf{r}_{l}^T
\widehat{C}_{l}\qquad \gamma'=
1-\frac{1}{2\alpha\gamma N}(\mathbf{r}_l,\widehat{C}_l\mathbf{r}_l)
\end{eqnarray}
Inserting in the equations to satisfy we have
\begin{eqnarray}
\frac{1}{N}\widehat{C}_{l}  &=&
\frac{1}{N}\widehat{C}_{l}
+ \frac{1}{N^2}
\widehat{C}_{l}
\frac{1}{2\alpha\gamma\gamma'}\mathbf{r}_l
\mathbf{r}_{l}^T
\widehat{C}_{l}
-\frac{1}{2\alpha N^2}
\widehat{C}_{l} \mathbf{r}_{l}
\mathbf{r}_{l}^T
\widehat{C}_{l}
- \frac{1}{2\alpha N^2}
\widehat{C}_{l} \mathbf{r}_{l}
\mathbf{r}_{l}^T
\widehat{C}_{l}
\left(\frac{2}{2N\alpha\gamma\gamma'}
(\mathbf{r}_l,\widehat{C}_l\mathbf{r}_l)\right)
\nonumber \\
&& 
- \frac{1}{2\alpha N^2}
\widehat{C}_{l} \mathbf{r}_{l}
\mathbf{r}_{l}^T
\widehat{C}_{l}
\left(\frac{1}{2N\alpha\gamma\gamma'}
(\mathbf{r}_l,\widehat{C}_l\mathbf{r}_l)\right)^2
\end{eqnarray}
which is satisfied if 
\begin{eqnarray}
\xi &=&
1 + 
2\xi\eta
+\xi^2\eta^2
\qquad\hbox{with}\qquad
\xi=\frac{1}{\gamma\gamma'}
\quad\hbox{and}\quad
\eta = 
\left(\frac{1}{2\alpha N}
(\mathbf{r}_l,\widehat{C}_l\mathbf{r}_l)\right)
\end{eqnarray}
Inserting
$\gamma' = 1 -\frac{\eta}{\gamma}$
and hence
$\xi=\frac{1}{\gamma-\eta}$
we have
$(\gamma-\eta)
= (\gamma-\eta)^2 + 2\eta(\gamma-\eta)
+\eta^2$
or 
$(\gamma-\eta)
=\frac{1-2\eta}{2} 
\pm \sqrt{(\frac{2\eta-1}{2})^2 
-\eta^2}$.
Taking the positive square root this is 
$\gamma
=\left(1 
+\sqrt{1- 4\eta}\right)/2$. \qed

This gives an almost closed form solution 
\begin{equation}
\label{eq:closed-form-purity}
-\ii A_l 
= \tilde{X}_l
\approx
N
\widehat{C}_{l}^{-1} 
 - 
\frac{1}{2\alpha}
\mathbf{r}_l
\mathbf{r}_{l}^T
\qquad
\alpha\approx
1+\frac{1}{2N}
\sum_{l=1}^L
(\mathbf{r}_l,\widehat{C}_{l}\mathbf{r}_l)
\end{equation}
Note that this solution has been obtained using the approximation $g(x)\approx N$, and one can hence check that
it is not the correct one for 
$\mathbf{r}=0$ or 'Case A' without the approximation 
$g(x)\approx N$.
The correct full solution one 
for the combination $-\ii A + B$ 
at $\mathbf{r}=0$ is by
    \eqref{eq:det-case-A}
$\frac{N}
{\widehat{C}+\ii\Omega}$.
In this section we have $N\frac{1}
{\widehat{C}}-N\frac{1}
{\widehat{C}}(\ii\Omega)\frac{1}
{\widehat{C}} + N{\cal O}(\widehat{C}^{-3})$
which are the first two terms in the expansion
in large $\widehat{C}$, and 
the difference is attributable to
the approximation $g(x)=N$.

\subsection{Higher purity ($x>2$)}
For $x>2$ we start from the same equations
\eqref{eq:D-definition-new},
\eqref{eq:Z-definition-new} and
\eqref{eq:constrain-equation-C-hat}
and change 
\eqref{eq:C-definition-new}
to
\begin{eqnarray}
\label{eq:C-definition-new2}
C&=&-\ii\sum_l A_l +
\frac{1}{4}v\left(\mathbf{1}_{x-1} +
e\,e^\intercal\right)v^\intercal
\end{eqnarray}
Similarly to above we write 
$\tilde{X}_l$ for $-\ii A_l$,
and later verify that at the stationary point this is a real symmetric matrix. Note that this set of stationary points $\tilde{X}_l$ will be different depending on the vector $v_A$, and hence different for different values of $x$.   
\begin{lemma}
The Sherman–Morrison–Woodbury formula (rank-$k$ resolvent update) gives
\begin{eqnarray}
\left[C^{-1}\right]_{ll'} &=& 
\tilde{X}_l^{-1}\mathbf{1}_{ll'} 
- 
\frac{1}{4}
\tilde{X}_l^{-1}
v_l
\left(
\left(\mathbf{1}_{x-1} +
e\,e^\intercal\right)^{-1}
+ 
\frac{1}{4}
\sum_{m}
v_m^T \tilde{X}_m^{-1}
v_m \right)^{-1}
v_{l'}^T \tilde{X}_{l'}^{-1}
\end{eqnarray}
where $v_{l}$ is a $2n_l\times (x-1)$ matrix
where each column vector is a 
$2n_l$-dimensional vector of type
$\mathbf{r}_l$ \textit{i.e}
\begin{equation}
v_{l} = \left(\begin{array}{ccccccc}
\mathbf{r}_l^{(1)}
&,&
\mathbf{r}_l^{(2)} &,&
\cdots &,&
\mathbf{r}_l^{(x-1)}
\end{array}\right)   
\end{equation}
\end{lemma}
\noindent
\textit{Proof:} Multiplying the the two expressions gives
\begin{eqnarray}
C^{-1}C &=&
\left(\tilde{X}^{-1} 
- 
\frac{1}{4}
\tilde{X}^{-1}
v
\left(
\left(\mathbf{1}_{x-1} +
e\,e^\intercal\right)^{-1}
+ 
\frac{1}{4}
\sum_{m}
v_m^T \tilde{X}_m^{-1}
v_m \right)^{-1}
v^T \tilde{X}^{-1}\right)
\left(\tilde{X} +
\frac{1}{4}v\left(\mathbf{1}_{x-1} +
e\,e^\intercal\right)v^\intercal\right)\nonumber\\
&=&\mathbf{1}
+ 
\tilde{X}^{-1}
\frac{1}{4}v
\left[\left(\mathbf{1}_{x-1} +
e\,e^\intercal\right)\right]v^\intercal
-
\frac{1}{4}
\tilde{X}^{-1}
v
\left[
\left(
\left(\mathbf{1}_{x-1} +
e\,e^\intercal\right)^{-1}
+ 
\frac{1}{4}
\sum_{m}
v_m^T \tilde{X}_m^{-1}
v_m \right)^{-1}\right]
v^T \nonumber \\
&&-
\frac{1}{4}
\tilde{X}^{-1}
v
\left[
\left(
\left(\mathbf{1}_{x-1} +
e\,e^\intercal\right)^{-1}
+ 
\frac{1}{4}
\sum_{m}
v_m^T \tilde{X}_m^{-1}
v_m \right)^{-1}
\frac{1}{4}v^T \tilde{X}^{-1}
v\left(\mathbf{1}_{x-1} +
e\,e^\intercal\right)\right]v^\intercal
\end{eqnarray}
The quantities inside the square brackets can be written as
\begin{eqnarray}
\left(
\left(\mathbf{1}_{x-1} +
e\,e^\intercal\right)^{-1}
+ 
\frac{1}{4}
\sum_{m}
v_m^T \tilde{X}_m^{-1}
v_m \right)^{-1}
\Big[\mathbf{1}_{x-1}+\frac{1}{4}
(v^T\tilde{X}^{-1}v)
\left(\mathbf{1}_{x-1} +
e\,e^\intercal\right) &&
\nonumber \\
\qquad\qquad\qquad\qquad-\mathbf{1}_{x-1}
- \frac{1}{4}
(v^T\tilde{X}^{-1}v)
\left(\mathbf{1}_{x-1} +
e\,e^\intercal\right)
\Big]
&=&0 \nonumber 
\end{eqnarray}
The identity $CC^{-1}=\mathbf{1}$ can be checked in the same way.
\qed

\noindent
The inner inverse matrix 
(the matrix is invertible) is
element-wise
\begin{equation}
\left(\mathbf{1}_{x-1} +
e\,e^\intercal\right)^{-1}_{kk'} =
\left[\mathbf{1}_{x-1}-\frac{1}{x}
e\,e^\intercal
\right]_{kk'} =
\mathbf{1}_{k,k'}-\frac{1}{x}
\end{equation}
and the inner sum is element-wise
\begin{equation}
\left[\sum_{m=1}^L
v_m^T \tilde{X}_m^{-1}
v_m \right]_{kk'}=
\sum_{m=1}^L 
(\mathbf{r}_m^{(k)})^T
\tilde{X}_m^{-1}
\mathbf{r}_m^{(k')}
\end{equation}
where $L$ are the number of blocks.
The outer matrix inverse is hence
\begin{equation}
\left(
\left(\mathbf{1}_{x-1} +
e\,e^\intercal\right)^{-1}
+ \frac{1}{4}
\sum_{m=1}^L
v_m^T \tilde{X}_m^{-1}
v_m \right)^{-1}
=   
\left(
\mathbf{1}_{x-1}-\frac{1}{x}
e\,e^\intercal
+
\frac{1}{4}
\sum_{m=1}^L 
(\mathbf{r}_m^{(k)})^T
\tilde{X}_m^{-1}
\mathbf{r}_m^{(k')}
\right)^{-1}
\end{equation}
The equations to satisfy are hence
(compare \eqref{eq:constraint-to-solve-l})
\begin{eqnarray}
\label{eq:constraint-to-solve-l-higher}
\widehat{C}_{l} &=&
N
\tilde{X}_l^{-1} 
- 
\frac{1}{4}
N
\tilde{X}_l^{-1}
v_l
\left(
\mathbf{1}_{x-1} 
-\frac{1}{x}e\,e^\intercal
+ 
\frac{1}{4}
\sum_{m=1}^L
v_m^T \tilde{X}_m^{-1}
v_m \right)^{-1}
v_{l}^T \tilde{X}_{l}^{-1}
\end{eqnarray}
By taking the matrix element on both sides we have
a constraint on the solution
\begin{eqnarray} (\mathbf{r}_l^{(k)},\widehat{C}_{l}\mathbf{r}_l^{(k')}) &=&
N
(\mathbf{r}_l^{(k)},\tilde{X}_l^{-1}\mathbf{r}_l^{(k')}) 
- 
\frac{1}{4}N
\sum_{tt'}
(\mathbf{r}_l^{(k)},\tilde{X}_l^{-1}\mathbf{r}_l^{(t)})
\left(A\right)^{-1}_{tt'}
(\mathbf{r}_l^{(t')},\tilde{X}_l^{-1}\mathbf{r}_l^{(k')}) \\\left(A\right)_{tt'}&\equiv&
\mathbf{1}_{tt'} 
-\frac{1}{x}
+ 
\frac{1}{4}
\sum_{m=1}^L
(\mathbf{r}_m^{(t)})^T 
\tilde{X}_m^{-1}
\mathbf{r}_m^{(t')} 
\end{eqnarray}
As the $\tilde{X}_m$ are symmetric, $A$ as defined above is a symmetric $(x-1)\times (x-1)$-dimensional matrix.
If $A$ is further taken an external invertible parameter matrix 
the constraint for $l$ is the quadratic matrix equation 
\begin{eqnarray}
R_l &=& N Y_l - \frac{1}{4}N Y_l A^{-1} Y_l 
\qquad
R_l=(\mathbf{r}_l^{(k)},\widehat{C}_{l}\mathbf{r}_l^{(k')})
\qquad
Y_l =
(\mathbf{r}_l^{(k)},\tilde{X}_l^{-1}\mathbf{r}_l^{(k')}) 
\end{eqnarray}
where $R_l$ and $Y_l$ are symmetric 
$(x-1)\times (x-1)$-dimensional matrices.
This has the solution
(compare \eqref{eq:alpha-solution})
\begin{eqnarray}
Y_l &=& 2A - 2A^{\frac{1}{2}}
\left(\mathbf{1}_{x-1} - \frac{1}{N}A^{-\frac{1}{2}}R_lA^{-\frac{1}{2}}\right)^{\frac{1}{2}}
A^{\frac{1}{2}}
\end{eqnarray}
while at the same time
\begin{eqnarray}
A &=& \mathbf{1}_{x-1} 
-\frac{1}{x}e\,e^\intercal
+ 
\frac{1}{4}
\sum_{m=1}^L Y_l
\end{eqnarray}
which means that $A$ satisfies
\begin{eqnarray}
4A - 4
\mathbf{1}_{x-1} 
+4\frac{1}{x}e\,e^\intercal
&=&
2LA
-2\sum_l
A^{\frac{1}{2}}
\left(\mathbf{1}_{x-1} - \frac{1}{N}A^{-\frac{1}{2}}R_lA^{-\frac{1}{2}}\right)^{\frac{1}{2}}
A^{\frac{1}{2}}
\end{eqnarray}
If it is enough to expand the matrix square roots on the right hand side to first order we have
(compare \eqref{eq:approximate-alpha})
\begin{eqnarray}
\label{eq:approximate-A}
A &\approx& 
\mathbf{1}_{x-1} 
-\frac{1}{x}e\,e^\intercal
+ \frac{1}{4N}\sum_l R_l
= \left(\mathbf{1}_{x-1} 
+e\,e^\intercal\right)^{-1}
+ \frac{1}{4N}(v^T\widehat{C}v)
\end{eqnarray}
The equations to satisfy can then be written
(compare \eqref{eq:constraint-to-solve-l-higher}
and \eqref{eq:constraint-to-solve-l-simplified})
\begin{eqnarray}
\frac{1}{N}\widehat{C}_{l} &=&
\tilde{X}_l^{-1} 
- 
\frac{1}{4}
\tilde{X}_l^{-1}
v_l
A^{-1}
v_{l}^T \tilde{X}_{l}^{-1}
\end{eqnarray}
\begin{lemma}
The previous equation can be solved as
\begin{eqnarray}
\label{eq:constraint-equation-solution-A}
\tilde{X}_l  &=&
N\widehat{C}_{l}^{-1}
- \frac{1}{4}
v_l A^{-\frac{1}{2}}
\Gamma_l^{-1}
A^{-\frac{1}{2}} v_l^T \\
\Gamma_l&=&\left(
\mathbf{1}_{x-1}+
\sqrt{\mathbf{1}_{x-1}-\frac{1}{N}
A^{-\frac{1}{2}} (v_l^T \widehat{C}v_l) A^{-\frac{1}{2}} }
\right)/2
\approx \mathbf{1}_{x-1}
\end{eqnarray}
\end{lemma}
\noindent
\textit{Proof}: 
If the equality holds we have
\begin{eqnarray}
\tilde{X}_l^{-1}  &=&
\left(
N\widehat{C}_{l}^{-1}
- \frac{1}{4}
v_l A^{-\frac{1}{2}}
\Gamma_l^{-1}
A^{-\frac{1}{2}} v_l^T
\right)^{-1}
\end{eqnarray}
where the right-hand side is a rank-k perturbation of the matrix inverse. 
The Sherman–Morrison–Woodbury formula  gives
\begin{eqnarray}
\tilde{X}_l^{-1} &=& 
\frac{1}{N}\widehat{C}_l 
+ 
\frac{1}{4N^2}
\widehat{C}_l 
v_l A^{-\frac{1}{2}}
\Gamma_l^{-\frac{1}{2}}\Gamma_l'^{-1}
\Gamma_l^{-\frac{1}{2}}
A^{-\frac{1}{2}} v_l^T
\widehat{C}_l \\
\Gamma_l' &=&
\mathbf{1}_{x-1}-
\frac{1}{4N}
\Gamma_l^{-\frac{1}{2}}A^{-\frac{1}{2}}
(v_l^T\widehat{C}v_l)A^{-\frac{1}{2}} \Gamma_l^{-\frac{1}{2}}
\end{eqnarray}
To conform to the previously used form of 
Sherman–Morrison–Woodbury formula we could alternatively write
\begin{eqnarray}
A^{-\frac{1}{2}}
\Gamma_l^{-\frac{1}{2}}\Gamma_l'^{-1}
\Gamma_l^{-\frac{1}{2}}
A^{-\frac{1}{2}}  &=&
\left(
A^{\frac{1}{2}} \Gamma_l A^{\frac{1}{2}}
-
\frac{1}{4N}
(v_l^T\widehat{C}v_l)
\right)^{-1}
\end{eqnarray}
Inserting the first form in the equations to satisfy we have
\begin{eqnarray}
\frac{1}{N}\widehat{C}_{l}  &=&
\frac{1}{N}\widehat{C}_{l}
+ \frac{1}{4N^2}
\widehat{C}_l 
v_l \left[A^{-\frac{1}{2}}
\Gamma_l^{-\frac{1}{2}}\Gamma_l'^{-1}
\Gamma_l^{-\frac{1}{2}}
A^{-\frac{1}{2}} \right]v_l^T
\widehat{C}_l
\nonumber \\
&&
-\frac{1}{4 N^2}
\widehat{C}_l
v_l
\left[
A^{-1}
\right]
v_{l}^T 
\widehat{C}_{l}
\nonumber \\
&&
-\frac{1}{4 N^2}
\widehat{C}_l
v_l
\left[
A^{-1}\left(\frac{1}{4N}(v_l^T \widehat{C}_lv_l)
A^{-\frac{1}{2}}
\Gamma_l^{-\frac{1}{2}}\Gamma_l'^{-1}
\Gamma_l^{-\frac{1}{2}}
A^{-\frac{1}{2}}
\right)
\right]
v_{l}^T 
\widehat{C}_{l}
\nonumber \\
&&
-
\frac{1}{4 N^2}
\widehat{C}_l
v_l\left[
\left(
A^{-\frac{1}{2}}
\Gamma_l^{-\frac{1}{2}}\Gamma_l'^{-1}
\Gamma_l^{-\frac{1}{2}}
A^{-\frac{1}{2}}
\frac{1}{4N}(v_l^T \widehat{C}_lv_l)\right)
A^{-1}
\right]
v_{l}^T 
\widehat{C}_{l}
\nonumber \\
&&
-
\frac{1}{4 N^2}
\widehat{C}_l
v_l\left[
\left(
A^{-\frac{1}{2}}
\Gamma_l^{-\frac{1}{2}}\Gamma_l'^{-1}
\Gamma_l^{-\frac{1}{2}}
A^{-\frac{1}{2}}
\frac{1}{4N}(v_l^T \widehat{C}_lv_l)\right)
A^{-1}
\left(\frac{1}{4N}(v_l^T \widehat{C}_lv_l)
A^{-\frac{1}{2}}
\Gamma_l^{-\frac{1}{2}}\Gamma_l'^{-1}
\Gamma_l^{-\frac{1}{2}}
A^{-\frac{1}{2}}
\right)
\right]
v_{l}^T 
\widehat{C}_{l}
\nonumber
\end{eqnarray}
which is satisfied if
\begin{eqnarray}
\Gamma_l^{-\frac{1}{2}}\Gamma_l'^{-1}
\Gamma_l^{-\frac{1}{2}}
&=&
\mathbf{1}_{x-1}
+
\left[
\left(\frac{1}{4N} A^{-\frac{1}{2}} v_l^T \widehat{C}_lv_l
A^{-\frac{1}{2}}\right)
\Gamma_l^{-\frac{1}{2}}\Gamma_l'^{-1}
\Gamma_l^{-\frac{1}{2}}
\right]
+
\left[
\Gamma_l^{-\frac{1}{2}}\Gamma_l'^{-1}
\Gamma_l^{-\frac{1}{2}}
\left(
\frac{1}{4N}(A^{-\frac{1}{2}}v_l^T \widehat{C}_lv_lA^{-\frac{1}{2}}
\right)
\right]
\nonumber \\
&&
+
\left[
\Gamma_l^{-\frac{1}{2}}\Gamma_l'^{-1}
\Gamma_l^{-\frac{1}{2}}
\left(
\frac{1}{4N}A^{-\frac{1}{2}}v_l^T \widehat{C}_lv_lA^{-\frac{1}{2}}\right)
\left(\frac{1}{4N}A^{-\frac{1}{2}}v_l^T \widehat{C}_lv_lA^{-\frac{1}{2}}\right)
\Gamma_l^{-\frac{1}{2}}\Gamma_l'^{-1}
\Gamma_l^{-\frac{1}{2}}
\right] 
\end{eqnarray}
Introducing $(x-1)\times(x-1)$-matrices
\begin{eqnarray}
    \xi &=& \Gamma_l^{-\frac{1}{2}}\Gamma_l'^{-1}
\Gamma_l^{-\frac{1}{2}}=\left(
\Gamma_l-
\frac{1}{4N}
A^{-\frac{1}{2}}
(v_l^T\widehat{C}v_l)A^{-\frac{1}{2}}
\right)^{-1}
\\
\eta &=& \frac{1}{4N}A^{-\frac{1}{2}}v_l^T \widehat{C}_lv_lA^{-\frac{1}{2}}
\quad\Rightarrow\quad
\xi=\left(\Gamma_l-\eta\right)^{-1}
\end{eqnarray}
the relation is 
\begin{eqnarray}
\xi &=&
\mathbf{1}_{x-1} + 
\xi\eta + \eta\xi
+\xi\eta^2\xi 
\end{eqnarray}
which we can write
\begin{eqnarray}
(\Gamma_l-\eta) &=&
(\Gamma_l-\eta)^2 + 
\eta(\Gamma_l-\eta) + (\Gamma_l-\eta)\eta
+\eta^2 
\end{eqnarray}
Similarly to the case of purity we can take the
positive square root (here matrix square root) which gives 
$\Gamma_l
=\left(\mathbf{1}_{x-1} 
+\sqrt{\mathbf{1}_{x-1}- 4\eta}\right)/2\approx \mathbf{1}_{x-1}$.
\qed

It is convenient to state the results obtained as
\begin{lemma}
\label{lemma:variational-solution}
We have a variational solution
\begin{eqnarray}
\label{eq:A_l-definition-new}
-\ii A_l=\tilde{X}_l  &=&
N\widehat{C}_{l}^{-1}
- \frac{1}{4}
v_l A^{-1}
 v_l^T 
\qquad A  
= \left(\mathbf{1}_{x-1} 
+e\,e^\intercal\right)^{-1}
+ \frac{1}{4N}(v^T\widehat{C}v)
\end{eqnarray}
and from this we have
\begin{eqnarray}
\label{eq:C-definition-new3}
C&=&
-\ii\sum_l A_l
+ \left(\mathbf{1}_{x-1} 
+e\,e^\intercal\right) =
N\widehat{C}^{-1}
+
\frac{1}{4}
v\left[\left(\mathbf{1}_{x-1} +
e\,e^\intercal\right)
- A^{-1}
\right]
v^\intercal
\end{eqnarray}
\end{lemma}
$A$ is a symmetric $(x-1)\times (x-1)$ matrix and $\tilde{X}_l$ 
as defined above is
therefore a symmetric 
$2N\times 2N$
matrix. Furthermore, for all not very large values of $v_l$ the matrix
$\tilde{X}_l$ is dominated by the first term which is positive, and $\tilde{X}_l$ is therefore in the large $N$ limit a positive matrix.
When $x=2$
the matrix $A$ reduces to the number
$A=\frac{1}{2}\alpha = \frac{1}{2}+\frac{1}{4N}\sum_l 
(\mathbf{r}_l,\widehat{C}_{l}\mathbf{r}_l)$
and the expression is the same as
\eqref{eq:closed-form-purity}.

Going back to the expression in
\eqref{eq:Tr-rho-power-x-3-app}
we have 
\begin{equation}
\label{eq:TrA-result}
\Tr_{2N}(-\ii A)\widehat{C}
= 2N^2
- \frac{1}{4}\Tr_{x-1}\left[
A^{-1}
v^\intercal
\widehat{C}v \right]
\quad\hbox{where}\quad 
\left(v^\intercal\widehat{C}
v\right)_{kk'}
= \sum_l (\mathbf{r}_l^{(k)}, \widehat{C}_l\mathbf{r}_l^{(k')}),
\end{equation}
and where the first trace is over $N$-dimensional phase
space, and the second trace is over the $x-1$-dimensional replica space.
\begin{lemma}
\label{lemma:C-inverse}
For later reference we will need
    \begin{eqnarray}
C^{-1} &=& \frac{1}{N}\widehat{C}
- \frac{1}{4N^2}\widehat{C}
v\left[\left(\left(\mathbf{1}_{x-1} +
e\,e^\intercal\right)
- A^{-1}\right)^{-1} 
+\frac{1}{4N}(v^\intercal \widehat{C}v) 
\right]^{-1}
v^\intercal \widehat{C}
\end{eqnarray}
\end{lemma}
\noindent
\textit{Proof:} 
The statement follows from
Sherman–Morrison–Woodbury formula and only needs to be checked.
To simplify the notation,
introduce 
$A'=\left(\mathbf{1}_{x-1} +
e\,e^\intercal\right)
- A^{-1}$ and 
multiply the two expressions:
\begin{eqnarray}
C^{-1}C &=&
\left(\frac{1}{N}\widehat{C} 
- 
\frac{1}{4N^2}
\widehat{C}v\left[ (A')^{-1}+\frac{1}{4N}(v^T\widehat{C}v)
\right]^{-1}v^T\widehat{C}\right)
\left(N\widehat{C}^{-1} 
+  
\frac{1}{4}vA' v^T\right) \nonumber \\
&=&\mathbf{1}_{2N}
+ \frac{1}{4N}\widehat{C} v\left[A'\right] v^T
- \frac{1}{4N}
\widehat{C}v\left[ (A')^{-1}+\frac{1}{4N}(v^T\widehat{C}v)
\right]^{-1}v^T \nonumber \\&&
- 
\frac{1}{4N}
\widehat{C}v\left[\left[ (A')^{-1}+\frac{1}{4N}(v^T\widehat{C}v)
\right]^{-1}(v^T\widehat{C}v)\frac{1}{4N}A' \right]v^T 
\end{eqnarray}
The quantities inside the square brackets can be written as
\begin{eqnarray}
\left[ (A')^{-1}+\frac{1}{4N}(v^T\widehat{C}v)
\right]^{-1}
\left(\mathbf{1}_{x-1} 
+ 
\frac{1}{4N}(v^T\widehat{C}v) A' 
- \mathbf{1}_{x-1} -
\frac{1}{4N}(v^T\widehat{C}v) A'\right)&=&0
\end{eqnarray}
The identity $CC^{-1}=\mathbf{1}$ can be checked in the same way.
\qed

\subsection{The matrix $B$ and the determinant $D_2$}
\label{sec:B-and-D_2}
From Lemma~\ref{lemma:simplifying-relations-B-and-combination}
we have 
\begin{eqnarray}
B
&=& 
\sum_k
\left(
\frac{N}{2}
- \sqrt{\lambda_k^2+\frac{N^2}{4}}\right)
(\ii\Omega) \left[\,S^\intercal 
\left(\ii\Omega\right)_k S\right] (\ii\Omega)
= 
-\sum_k \frac{\lambda_k^2}{g(\lambda_k)}
(\ii\Omega) \left[\,S^\intercal 
\left(\ii\Omega\right)_k S\right] (\ii\Omega)
\nonumber
\end{eqnarray}
where 
$g(x) =  \frac{N}{2}+\sqrt{\frac{N^2}{4}+x^2}
\approx N$. On the other hand, from
\eqref{eq:B-reduced-with-s_k} with all signs negative we have
\begin{eqnarray}
B
&=& 
-\sum_k
\frac{\lambda_k}{g(\lambda_k)}
\left(C^{\frac{1}{2}}\ket{k,+}\bra{k,+}C^{\frac{1}{2}}-
    C^{\frac{1}{2}}\ket{k,-}\bra{k,-}C^{\frac{1}{2}}\right)
\approx -\frac{1}{N} C^{\frac{1}{2}} A C^{\frac{1}{2}}   
\end{eqnarray}
where this matrix $A$ stands for the expression $C^{\frac{1}{2}} (\ii\Omega)  C^{\frac{1}{2}}$.
This hence implies
\begin{eqnarray}
B &=& -\frac{1}{N} C (\ii\Omega)C
= -N \widehat{C}^{-1}(\ii\Omega)
\widehat{C}^{-1}
-
\widehat{C}^{-1}
(\ii\Omega)
\frac{1}{4}
v\left[\left(\mathbf{1}_{x-1} +
e\,e^\intercal\right)
- A^{-1}\right]
v^\intercal 
\nonumber \\
&&
-\frac{1}{4}
v\left[\left(\mathbf{1}_{x-1} +
e\,e^\intercal\right)
- A^{-1}
\right]
v^\intercal
(\ii\Omega)
\widehat{C}^{-1}
-\frac{1}{16}
v\left[\left(\mathbf{1}_{x-1} +
e\,e^\intercal\right)
- A^{-1}
\right]
\frac{1}{N}(v^\intercal (\ii\Omega)
v)\times
\nonumber \\
&&
\times\left[\left(\mathbf{1}_{x-1} +
e\,e^\intercal\right)
- A^{-1}
\right]
v^\intercal
\end{eqnarray}
where  
$\frac{1}{N}\left(v^\intercal (\ii\Omega)
v\right)_{kk'}=\frac{1}{N}
\sum_l \left(\mathbf{r}_l^{(k)}, (\ii\Omega)
\mathbf{r}_l^{(k')}\right)$
and hence $\frac{1}{N}\left(v^\intercal (\ii\Omega)
v\right)_{kk}=0$.
Clearly $B$ is also a finite-rank perturbation of a base matrix, in this case 
$-N \widehat{C}^{-1}(\ii\Omega)
\widehat{C}^{-1}$.
Going back to the expression in
\eqref{eq:Tr-rho-power-x-3}
we have
\begin{eqnarray}
\label{eq:TrB-result}
\Tr_{2N}(\ii\Omega) B
&=&-\frac{1}{N}\Tr_{2N}\left((i\Omega)C\right)^2
= -N\Tr_{2N}\left((i\Omega)\widehat{C}^{-1}\right)^2
\nonumber \\
&&
-\frac{1}{2}\Tr_{x-1}
\left(
\left[v^\intercal (\ii\Omega)\widehat{C}^{-1}
(\ii\Omega)
v\right]
\left[\left(\mathbf{1}_{x-1} +
e\,e^\intercal\right)
- A^{-1}
\right]\right)\nonumber \\
&&
-\frac{1}{16N}\Tr_{x-1}
\left(
\left[v^\intercal
(\ii\Omega)
v\right]
\left[\left(\mathbf{1}_{x-1} +
e\,e^\intercal\right)
- A^{-1}\right]\right)^2
\end{eqnarray}
Since $\widehat{C}^{-1}$ is a diagonal matrix which commutes with $\Omega$ we have
$ -N\Tr_{2N}\left((i\Omega)\widehat{C}^{-1}\right)^2=-N\sum_i \mu_i^{-2}$
and
$\left[v^\intercal (\ii\Omega)\widehat{C}^{-1}
(\ii\Omega)
v\right]=\left[v^\intercal \widehat{C}^{-1}
v\right]$.

The determinant $D_2$ from \eqref{eq:Tr-rho-power-x-3} is
\begin{eqnarray}
D_2(A,B,v)&=&
{\det}_{2N}\left[\frac{1}{4}v\left(\mathbf{1}_{x-1} +e\,e^\intercal\right)v^\intercal
+\epsilon\mathbf{1}_{2n}-\ii A+B\right] 
= {\det}_{2N}\left[C+B\right]
\nonumber
\end{eqnarray}
By inserting $B$ we have
\begin{eqnarray}
\label{eq:D-result}
D_2 = {\det}_{2N}\left[
C -\frac{1}{N}C(\ii \Omega) C \right]
&=& {\det}_{2N} C\times
{\det}_{2N}\left(\mathbf{1}_{2N} -\frac{1}{N} (\ii\Omega)C\right)
\nonumber \\
&=&
{\det}_{2N} C \times 
{\det}_{2N}\left(\mathbf{1}_{2N} -\frac{1}{N} H' C H'\right)
\end{eqnarray}
with $H'=\otimes_i \left[e^{-\frac{\ii\pi}{4}}\frac{1}{\sqrt{2}}\left(\begin{array}{cc} 1 & 1 \\ -1 & 1\end{array}\right)\right]_i$\footnote{\,This equality follows from $(H')^2=(\ii\Omega)$.}.
Inserting $C$
\begin{eqnarray}
\label{eq:D-result}
D_2 &=& {\det}_{2N}\left[
C -\frac{1}{N}C(\ii \Omega) C \right]
= {\det}_{2N} C\times  {\det}_{2N}\left(\mathbf{1}_{2N} - (\ii \Omega) \widehat{C}^{-1}
-
\frac{1}{4N}
(\ii\Omega)v\left[\left(\mathbf{1}_{x-1} +
e\,e^\intercal\right)
- A^{-1}
\right]
v^\intercal
\right) \nonumber \\
&=& 
{\det}_{2N}\frac{N}{\widehat{C}}\times
{\det}_{x-1}\left(\mathbf{1}_{x-1}+\frac{1}{4}
\left[\left(\mathbf{1}_{x-1} +
e\,e^\intercal\right)
- A^{-1}
\right]
\left[\frac{1}{N} (v^\intercal
\widehat{C}v_A) \right]\right)\times
 {\det}_{2N}\left(\frac{\widehat{C} - (\ii \Omega)}{ \widehat{C}}\right)
  \nonumber \\
&&\times
 {\det}_{x-1}\left(\mathbf{1}_{x-1}-\frac{1}{4}
\left[\left(\mathbf{1}_{x-1} +
e\,e^\intercal\right)
- A^{-1}
\right]
\left[\frac{1}{N} (v^\intercal
\frac{\widehat{C}(\ii\Omega)}{\widehat{C}-(\ii\Omega)} v) \right]\right)
\end{eqnarray}

\section{Fluctuations around stationary phase}
We have from above variational fixed points $A^*$
and $B^*$, and note that the  
$D_2$ can be written
\begin{eqnarray}
D_2(A,B,v) &=&
D_2(A^*,B^{*},v) \,\,
{\rm e}^{\,\sum_n \frac{(-1)^{n+1}}{n}
\Tr\left[\left((-\ii\delta A+\delta B) M\right)^n\right]} \\
D_2(A^*,B^{*},v) &=& {\det}^{-1}M\qquad
M\equiv\frac{1}{Q(v)-\ii A^* + B^*}
\end{eqnarray}
We want to evaluate
\begin{displaymath}
    \int {\rm d}\delta A\,{\rm d}\delta B\, D_2(A,B,v)^{-N}
\,{\rm e}^{-\ii\Tr\left [A\widehat{C}\right]}
\,{\rm e}^{-\ii\Tr\left [B\Omega\right]}  
\end{displaymath}
$B^*$ is an antisymmetric matrix which we know from above is imaginary while $Q$ and $-\ii A^*$ are real symmetric. Hence $M$ is a hermitian matrix, which we will here assume to be positive (otherwise the Gaussian integral over the quadratic fluctuations is not well defined). 
It is of interest that using
the original variational equation determining $B^*$ we would have
\begin{equation}
\label{eq:M_i-constraint-Omega}
M_i\equiv\frac{1}{2\ii}\left(M-\overline{M}\right)
= 
\frac{1}{2\ii}\left(
\frac{1}{Q(v)-\ii A^* + B^*}
-
\frac{1}{Q(v)-\ii A^* - B^*}
\right)=
\frac{1}{N}\Omega
\end{equation}
but in the approximate solution pursued here we have
the more involved expression
\begin{equation}
\label{eq:M_i-constraint-not-Omega}
M_i
\approx \frac{1}{2\ii}
\left(\frac{1}{C-\frac{1}{N} C (\ii\Omega)C}
-\frac{1}{C+\frac{1}{N} C (\ii\Omega)C}\right)
= \frac{1}{N}\Omega\frac{1}{\mathbf{1}-\frac{1}{N^2}\left(C^{\frac{1}{2}}(\ii\Omega)C^{\frac{1}{2}}\right)^2}
\end{equation}
There is a difference in the multiplicative factor, but only for absolute eigenvalues $\lambda_k$ of
$C^{\frac{1}{2}}(\ii\Omega)C^{\frac{1}{2}}$ approaching $N$
from below,
which using the 'Case A' relation 
$\lambda_k=\frac{N\mu_k}{\mu_k^2-1}$ means eigenvalues 
$\mu_k$ of the constraint matrix $\widehat{C}$ approaching $1$ from above, modes which we have removed from the model.
Hence in the approximation pursued here it is consistent
to have either \eqref{eq:M_i-constraint-not-Omega}
or \eqref{eq:M_i-constraint-Omega}.
For the real part we have similarly
\begin{eqnarray}
\label{eq:M_r-constraint-Omega}
M_r\equiv\frac{1}{2}\left(M+\overline{M}\right)
&=& 
\frac{1}{2}\left(
\frac{1}{Q(v)-\ii A^* + B^*}
+
\frac{1}{Q(v)-\ii A^* - B^*}
\right) \nonumber \\
&\approx&\frac{1}{2}
\left(\frac{1}{C-\frac{1}{N} C (\ii\Omega)C}
+\frac{1}{C+\frac{1}{N} C (\ii\Omega)C}\right)
= 
C^{-\frac{1}{2}}
\frac{1}{\mathbf{1}-\frac{1}{N^2}\left(C^{\frac{1}{2}}(\ii\Omega)C^{\frac{1}{2}}\right)^2}
C^{-\frac{1}{2}} 
\nonumber \\
&\approx& C^{-1}
\end{eqnarray}
and it is also consistent to take $M_r\approx C^{-1}$.

\subsection{Integral over $\delta B$}
\label{sec:fluctuations-in-B}
The variational fixed point 
$A^*$ and $B^*$
is such that the terms linear in 
$\delta A$ and $\delta B$ in ${\rm e}^{-N\Tr\left[(-\ii\delta A+\delta B)M\right]}$ cancel with
those in the Fourier constraints 
${\rm e}^{-\ii\Tr\left [\left(A^*+\delta A\right)\widehat{C}\right]}$
and ${\rm e}^{-\ii\Tr\left [\left(B^*+\delta B\right)\Omega\right]}$. 
The integral over $\delta B$ is 
to quadratic order a Gaussian matrix integral 
\begin{displaymath}
\int {\rm d}(\delta B)
\,
{\rm e}^{\frac{N}{2}
\Tr\left[M
\delta B
M
\delta B\right]
-\ii 
N
\Tr\left[M
\delta B
M
\delta A\right]
}
\end{displaymath}
which will give will give a determinant of an operator times the exponential of a quadratic functional of $\delta A$.
Re-writing the first exponent as $-\frac{N}{2}\mathrm{vec}(\delta B)^\intercal
\Pi_A\left(M\otimes M^{\intercal}\right)\Pi_A\mathrm{vec}(\delta B)$ 
where $\Pi_A$ is the projection on the asymmetric part and $\mathrm{vec}^T(\delta B)=-\mathrm{vec}(\delta B)$ since $\delta B$ is asymmetric,
the expression is 
\begin{displaymath}
\left(\frac{2\pi}{N}\right)^{\frac{N(2N-1)}{2}}
\det\left(\Pi_A\left[M\otimes M^{\intercal}\right]\Pi_A\right)^{-\frac{1}{2}}
\,{\rm e}^{-\frac{N}{2}F(M,\delta A)}
\end{displaymath}
$M$ is hermitian, hence
in a diagonal basis 
\begin{equation}
M =
\sum_k 
\nu_k\ket{k}\bra{k}
\qquad
\hbox{and}\qquad
M^{\intercal} =
\sum_k 
\nu_k\overline{\ket{k}}\overline{\bra{k}}
\nonumber\end{equation} 
where $\overline{\ket{k}}$ is the complex conjugate of $\ket{k}$.  
Then
\begin{equation}
M \otimes M^{\intercal}=
\sum_{kl}
\nu_k
\nu_l
\left(
\ket{k}\bra{k}
\otimes
\overline{\ket{l}}\overline{\bra{l}}
\right)=
\sum_{kl}
\nu_k
\nu_l
\left(
\ket{k}
\overline{\ket{l}}
\bra{k}
\overline{\bra{l}}
\right)
\end{equation}
and the projection on the asymmetric part is
\begin{equation} \Pi_A(M \otimes M^{\intercal})\Pi_A=
\sum_{k<l} 
\nu_k
\nu_l
\left(
\ket{k}
\overline{\ket{l}}
\bra{k}
\overline{\bra{l}}
-
\ket{l}
\overline{\ket{k}}
\bra{l}
\overline{\bra{k}}
\right)
\end{equation}   Hence
\begin{lemma}
\label{lemma:anti-symmetric-determinant}
The fluctuation determinant from integrating $\delta B$ is
\begin{equation}
\det\left(\Pi_A\left[M\otimes M^{\intercal}\right]\Pi_A\right)^{-\frac{1}{2}}
= \prod_{k<l}
\left(\lambda_k\lambda_l\right)^{-\frac{1}{2}}
= \left(\det M\right)^{-\frac{2N-1}{2}}
\end{equation}
\end{lemma}
\noindent
The part  
$\left(\det M\right)^{-N}$
cancels with $D_2(A^*,B^*,v)^{-N}$, so what remains of this can be written
$D_2(A^*,B^*,v)^{-\frac{1}{2}}$.
Using $M\sim N^{-1}$ and assuming $M$ dominated by diagonal elements, the quadratic form
$ N\Tr\left[M\delta B M\delta B\right]=N\mathrm{vec}(\delta B)^\intercal \mathrm{vec}( M\delta BM)\sim N\times \frac{2N(2N-1)}{2}\times N^{-2}\Delta^2 B$, where $\Delta^2 B$ is the typical size of the matrix elements squared. 
Hence to get $N\Tr\left[(M\delta B)^2\right]\sim 1$, the typical $\Delta^2 B$ cannot be larger than $N^{-1}$, while
each separate element cannot be larger (if the other are vanishingly small) than $N$.
If $\delta B$ is basically a full $2N\times 2N$ matrix while $M$ is basically diagonal, 
the third order term 
$N\Tr\left[(M\delta B)^3\right]$ is $N\times
N^3 \times N^{-3} 
\times N^{-\frac{3}{2}}
\sim
N^{-\frac{1}{2}}$, and the fourth order term is $N\Tr\left[(M\delta B)^4\right]$ is 
$N\times
N^4 \times N^{-4}
\times N^{-\frac{4}{2}}
\sim
N^{-1}$. Hence in the limit of very large
$N$ it seems reasonable to consider  fluctuations to second order only.

Turning now to the quadratic form in $\delta A$ we note that $-\ii N\Tr\left[M\delta A M \delta B\right]$ equals 
$\ii N
\mathrm{vec}(\delta B)^\intercal
\mathrm{vec}(M\delta A M)$
and the quadratic form is 
\begin{equation}
F(M,\delta A)
=
\mathrm{vec}(M\delta A M)^\intercal \Pi_A\left(M^{-1}\otimes M^{-\intercal}\right)\Pi_A \mathrm{vec}(M\delta A M)  
\end{equation}
\begin{lemma}
$F(M,\delta A)=0$.
\end{lemma}
Proof: We make use of the diagonal representation and note that 
\begin{equation} \Pi_A(M^{-1} \otimes M^{-\intercal})\Pi_A=
\sum_{k<l} 
\frac{1}{\nu_k
\nu_l}
\left(
\ket{k}
\overline{\ket{l}}
\bra{k}
\overline{\bra{l}}
-
\ket{l}
\overline{\ket{k}}
\bra{l}
\overline{\bra{k}}
\right)
\end{equation}
Hence
\begin{eqnarray}
F(M,\delta A)
&=&
\sum_{k<l}\frac{1}{\nu_k\nu_l}\Big(\Tr\left[
(M\delta A M)\ket{k}\bra{k}(M\delta A M)\ket{l}\bra{l}
\right] \nonumber \\
&&\quad-
\Tr\left[
(M\delta A M)\ket{l}\bra{l}(M\delta A M)\ket{k}\bra{k}
\right]\Big) \nonumber \\
&=&
\sum_{k<l}\nu_k\nu_l\Big(\Tr\left[\delta A \ket{k}\bra{k}\delta A \ket{l}\bra{l}
\right] \nonumber \\
&&\quad-
\Tr\left[
\delta A \ket{l}\bra{l}\delta A \ket{k}\bra{k}
\right]\Big) = 0
\end{eqnarray}
where the last equality follows from cyclicity of the trace, for each combination of $k$ and $l$ separately. \qed

\subsection{Integral over $\delta A$}
\label{sec:fluctuations-A}
The remaining integral over $\delta A$ is 
to quadratic order the Gaussian matrix integral 
\begin{displaymath}
\int {\rm d}(\delta A)
\,
{\rm e}^{-\frac{N}{2}
\Tr\left[M
\delta A
M
\delta A\right]
}
\end{displaymath}
Let $L$ be the number of blocks, and let $X_l=\mathrm{vec}(\delta A_l)$
be the vectorization of
the symmetric matrix $\delta A_l$.
Let further $X=\oplus_l X_l$
be the concatination
of these vectors.
Then we can write
the integral as
\begin{displaymath}
\int {\rm d} X
\,
{\rm e}^{-\frac{N}{2}
\left(X^T {\cal K} X\right)
}
\quad\hbox{where}
\quad
{\cal K}:X \to 
\Pi_{bd,s}\circ \left[\left(M\otimes M^T\right) X\right]
\end{displaymath}
and where $\Pi_{bd,s}$ is the projection on the subspace of symmetric block-diagonal matrices. 
By the approximate expression
 $M\approx C^{-1}+\frac{\ii}{N}\Omega$
and 
by the fact that 
$\Tr\left[C^{-1}
\delta A
(\ii\Omega)
\delta A\right]$ vanishes~\footnote{\,This 
holds for any symmetric $C^{-1}$
and symmetric $\delta A$.}
we can represent the action of the operator as
\begin{displaymath}
{\cal K}:X \to 
\Pi_{bd,s}\circ \left[\left(C^{-1}\otimes C^{-T}\right) X
-\frac{1}{N^2}
\left(\Omega\otimes \Omega^T\right)X
\right]
\end{displaymath}
When acting on symmetric block-diagonal matrices
both terms inside the bracket are symmetric and the second is also block diagonal.
We can then use the result of
Lemma~\ref{lemma:C-inverse} 
that
$C^{-1}$ is block-diagonal plus a finite-rank perturbation
such that
\begin{eqnarray}
\label{eq:K-cal-def}
{\cal K}\left(A_l\right)
&=&
\frac{1}{N^2}{\cal K}^{(2)}\left(A_l\right)
+ \frac{1}{N^3}{\cal K}^{(3)}\left(A_l\right)
+ \frac{1}{N^4}{\cal K}^{(4)}\left(A_l\right)
\end{eqnarray}
where order by order
\begin{eqnarray}
{\cal K}^{(2)}\left(A_l\right)
&=&
\left(\widehat{C}_l \delta A_l \widehat{C}_l
- \Omega_l \delta A_l \Omega_l \right)\\
{\cal K}^{(3)}\left(A_l\right)
&=&
- \frac{1}{4}\left(\widehat{C}_l
v_l R^{-1}
v_l^\intercal \widehat{C}_l
\delta A_l \widehat{C}_l
+\widehat{C}_l
\delta A_l 
\widehat{C}_l
v_l R^{-1}
v_l^\intercal \widehat{C}_l \right)\\
{\cal K}^{(4)}\left(A_l\right)
&=&
\frac{1}{16}\left(
\sum_k \widehat{C}_k
v_k R^{-1}
v_l^\intercal \widehat{C}_l
\delta A_l \widehat{C}_l
R^{-1}
v_k^\intercal \widehat{C}_k\right)
\end{eqnarray}
and
\begin{eqnarray}
A &=& 
\left(\mathbf{1}_{x-1} 
+e\,e^\intercal\right)^{-1}
+ \frac{1}{4N}(v^T\widehat{C}v)
\quad
A'\equiv\left(\mathbf{1}_{x-1} +
e\,e^\intercal\right)
- A^{-1}  
\quad R \equiv \left(A'\right)^{-1} 
+\frac{1}{4N}(v^\intercal \widehat{C}v) 
\nonumber 
\end{eqnarray}
${\cal K}^{(2)}$ can be considered as
acting separately on the $n_l^2$ mode-mode $2\times 2$ submatrices of the $2n_l\times 2n_l$-dimensional matric $\delta A_l$. We have
\begin{equation}
{\cal K}^{(2)}
\left(\begin{array}{cc} a_{ij} & b_{ij} \\
c_{ij} & d_{ij}\end{array}\right)
= 
\left(\begin{array}{cc} \mu_i\mu_j a_{ij} - d_{ij} & \mu_i\mu_j 
 b_{ij} + c_{ij}\\
\mu_i\mu_j  c_{ij} + b_{ij} & \mu_i\mu_j  d_{ij}  - a_{ij} \end{array}\right)
\end{equation}
and since every symplectic eigenvalue $\mu_i$ of $\widehat{C}$ is larger than one this can be inverted to
\begin{equation}
\left[{\cal K}^{(2)}\right]^{-1}
\left(\begin{array}{cc} a_{ij} & b_{ij} \\
c_{ij} & d_{ij}\end{array}\right)
= 
\frac{1}{\mu_i^2\mu_j^2-1}
\left(\begin{array}{cc} \mu_i\mu_j a_{ij} + d_{ij} & \mu_i\mu_j b_{ij} - c_{ij}\\
\mu_i\mu_j c_{ij} - b_{ij} & \mu_i\mu_j d_{ij}  + a_{ij} \end{array}\right)
\end{equation}
and then 
\begin{eqnarray}
\int {\rm d} X
\,
{\rm e}^{-\frac{N}{2}
\left(X^T {\cal K} X\right)
} &=&
\left(2\pi N\right)^{\sum_l \frac{n_l(n_l+1)}{2}}
\left({\det}\,{\cal K}^{(2)}\right)^{-\frac{1}{2}} 
\times \nonumber \\
&&
\left({\det}\left(\mathbf{1}+\frac{1}{N} 
\left[{\cal K}^{(2)}\right]^{-1}
{\cal K}^{(3)}
+ \frac{1}{N^2} 
\left[{\cal K}^{(2)}\right]^{-1}
{\cal K}^{(4)}+\ldots
\right)
\right)^{-\frac{1}{2}}
\end{eqnarray}
where the last square root of determinant can be written
\begin{displaymath}
{\rm e}^{-\frac{1}{2N}
\Tr \left(\left[{\cal K}^{(2)}\right]^{-1}
{\cal K}^{(3)}\right)
+
\frac{1}{8N^2}
\Tr \left(\left[{\cal K}^{(2)}\right]^{-1}
{\cal K}^{(3)}\right)^2
- 
\frac{1}{2N^2}
\Tr \left(\left[{\cal K}^{(2)}\right]^{-1}
{\cal K}^{(4)}\right)
+\ldots }
\end{displaymath}
We assume that $\frac{1}{N}(v^T O v)$ is of the same order as the operator $O$, which is a combination of $\widehat{C}$, $\left[{\cal K}^{(2)}\right]^{-1}$, etc. Then $\frac{1}{N}(v_l^T O v_l)$
is of relative order $\frac{n_l}{N}$
and the higher terms can be ignored
in the large-$N$ limit,
that is 
\begin{eqnarray}
{\det}\,{\cal K}^{(2)}&\approx& N ^{\sum_l n_l(2n_l+1)}{\det}\,{\cal K}^{(2)} 
= 
\left[
N^{\sum_l 3 n_l}
\prod_{i} \left(\mu_i^2+1\right)\left(\mu_i^4-1\right)
\right] \nonumber \\
&&\qquad 
\left[
N^{\sum_l 2 n_l(n_l-1)}
\prod_l \prod_{i<j \atop 
i,j\,\in\, \mathrm{block}\, l} \left(\mu_i^2\mu_j^2-1\right)^2
\right]
\end{eqnarray}
This factor should be the same for determinants $D_2$ and $D_1$, and
should therefore cancel between the two.

\section{Putting it all together}
Returning now to \eqref{eq:Tr-rho-power-x-3}
we have 
\begin{eqnarray}
\label{eq:final-result-1}
\left\langle\Tr_A
\left[\rho_{C_A}^x\right]\right\rangle
&=& 
\frac{1}
{(2\pi)^{N_A(x-1)}}
\int_{\mathbb{R}^{2N_A(x-1)}}
dv\,
{\rm e}^{\frac{i}{4}\mathrm{Tr}\left[Jv^T\Omega v \right]}
\,
{\rm e}^{-\frac{1}{4}\Tr_{x-1}\left[
A^{-1}
v^\intercal
\widehat{C}v \right]}
\nonumber \\
&& \times
{\rm e}^{
-\frac{1}{2}\Tr_{x-1}
\left(
\left[v^\intercal \widehat{C}^{-1}
v\right]
A'\right)
-\frac{1}{16N}\Tr_{x-1}
\left(
\left[v^\intercal
(\ii\Omega)
v\right]
A'\right)^2} \nonumber \\
&& \times
{\det}_{x-1}\left(\mathbf{1}_{x-1}+\frac{1}{4}
A'
\left[\frac{1}{N} (v^\intercal
\widehat{C}v) \right]\right)^{-\frac{1}{2}}
\nonumber \\
&&\times
 {\det}_{x-1}\left(\mathbf{1}_{x-1}-\frac{1}{4}
A'
\left[\frac{1}{N} (v^\intercal
\frac{\widehat{C}(\ii\Omega)}{\widehat{C}-(\ii\Omega)} v) \right]\right)^{-\frac{1}{2}} \\
&&\quad A= 
\left(\mathbf{1}_{x-1} 
+e\,e^\intercal\right)^{-1}
+ \frac{1}{4N}(v^T\widehat{C}v)\nonumber \\
&&\quad A'= 
\left(\mathbf{1}_{x-1} 
+e\,e^\intercal\right) - A^{-1}
\nonumber
\end{eqnarray}
where the contribution from ${\rm e}^{\Tr -\ii A_l\widehat{C}_l}$
is in \eqref{eq:TrA-result},
the contributions from
${\rm e}^{\Tr\ii \Omega B}$
 is in \eqref{eq:TrB-result}
 and the contributions from $D_2$
 (to power $-\frac{1}{2}$)
is in \eqref{eq:D-result}.

When $N_A\ll N$ (relatively small subsystem) we can assume that 
$\frac{1}{4N}(v^T\widehat{C}v)\approx 0$ for all reasonable values of $v$. In that limit the expression simplifies considerably to 
\begin{eqnarray}
\label{eq:final-result-2}
\left\langle\Tr_A
\left[\rho_{C_A}^x\right]\right\rangle
&=& 
\frac{1}
{(2\pi)^{N_A(x-1)}}
\int_{\mathbb{R}^{2N_A(x-1)}}
dv\,
{\rm e}^{\frac{i}{4}\mathrm{Tr}\left[Jv^T\Omega v \right]}
\,
{\rm e}^{-\frac{1}{4}\Tr_{x-1}\left[
\left(\mathbf{1}_{x-1} 
+e\,e^\intercal\right)
v^\intercal
\widehat{C}v \right]}
\end{eqnarray}
which can be recognized as eq.~B18 in \cite{3authors}. Hence, we recover the results of \cite{3authors} for the special case of a small subsystem.

\subsection{Self-consistent solution, lowest order}
In deriving \eqref{eq:final-result-1} we have assumed that for each block $A$ can be treated as a constant external matrix, therefore 
$\frac{1}{4N}(v^T\widehat{C}v)$ is a  constant external $(x-1)\times(x-1)$-matrix. 
Using that $\widehat{C}$ is diagonal and commutes with $\Omega$
we can write the first three terms 
in the exponent in \eqref{eq:final-result-1} (neglecting for the moment  the trace squared matrix) as
a quadratic form in the mode variables
$\mathbf{r}_i^{(k)}=\left(q_i^{(k)},p_i^{(k)}\right)$
\footnote{$q_i^{(k)}$ and $p_i^{(k)}$ are the quadrature variables of mode $i$ in the $k$'th copy of the integration variables collected in the overall variable $v$.}:
\begin{displaymath}
-\frac{1}{4}\sum_{kk'i}
\left(q_i^{(k)} \\ p_i^{(k)}\right)
M^{(i)}_{kk'}\left(\begin{array}{cc}
q_i^{(k')} \\ p_i^{(k')}\end{array}\right) 
\qquad
M^{(i)}_{kk'} =
\left(\begin{array}{cc}
\mu_i A^{-1}_{kk'}+2\mu_i^{-1}A'_{kk'} & -\ii J_{kk'}\\
\ii J_{kk'} & \mu_i A^{-1}_{kk'}+2\mu_i^{-1}A'_{kk'}
\end{array}\right)
\end{displaymath}
If the matrices $M^{(i)}$ 
(in the indices $k$ and $k'$) are positive for each $i$ the integral in \eqref{eq:final-result-1} is dominated by these terms, and the trace squared matrix (a quartic term) can be neglected. 

We look for a self-consistent solution, and first note that when, in fact, the quartic term can be neglected, we have  
\begin{eqnarray}
\frac{1}{(2\pi)^{N_A(x-1)}}
\int_{\mathbb{R}^{2N_A(x-1)}}
dv\,
{\rm e}^{\frac{i}{4}\mathrm{Tr}\left[Jv^T\Omega v \right]}
\,
{\rm e}^{-\frac{1}{4}\Tr_{x-1}\left[
A^{-1}
v^\intercal
\widehat{C}v \right]}
\,
{\rm e}^{
-\frac{1}{2}\Tr_{x-1}
\left(
\left[v^\intercal \widehat{C}^{-1}
v\right]
\left[A'
\right]\right)
} &=& \nonumber \\
\qquad\qquad 2^{N_A(x-1)} 
\prod_{i\in\,\mathrm{subset}\, A} \left({\det}_{2\times(x-1)} M^{(i)} \right)^{-\frac{1}{2}} &&
\end{eqnarray}
where the determinants are in the replica space times the quadrature variables of each mode (because the quadratic form couples the quadrature variables of the replicas in one mode, but not variables in different modes).
The inverse of $M^{(i)}$ is
\begin{eqnarray}
\label{eq:inverse-M}
\left(M^{(i)}\right)^{-1} &=&
\frac{1}{2}
\left(\begin{array}{rr}
\left(
\frac{1}{\mu_i A^{-1}+2\mu_i^{-1}A'+J}+
\frac{1}{\mu_i A^{-1}+2\mu_i^{-1}A'-J}\right)
& -\ii\left(\frac{1}{\mu_i A^{-1}+2\mu_i^{-1}A'+J}-
\frac{1}{\mu_i A^{-1}+2\mu_i^{-1}A'-J}\right)\\
\ii\left(\frac{1}{\mu_i A^{-1}+2\mu_i^{-1}A'+J}-
\frac{1}{\mu_i A^{-1}+2\mu_i^{-1}A'-J}\right) & 
\left(\frac{1}{\mu_i A^{-1}+2\mu_i^{-1}A'+J}+
\frac{1}{\mu_i A^{-1}+2\mu_i^{-1}A'-J}\right)
\end{array}\right)\nonumber \\
&&
\end{eqnarray}
In the large $N$ limit  we thus have
\begin{equation}
\label{eq:self-consistency-solution-lowest-order}
A- 
\left(\mathbf{1}_{x-1} 
+e\,e^\intercal\right)^{-1}
= \frac{1}{4N}(v^T\widehat{C}v)
= \frac{1}{2N} 
\sum_{i\in\,\mathrm{subset}\, A}
\left(\frac{\mu_i}{\mu_i A^{-1}+2\mu_i^{-1}A'+J}+
\frac{\mu_i}{\mu_i A^{-1}+2\mu_i^{-1}A'-J}\right)
\end{equation}
which is a lowest-order self-consistent equation for $A$ and the derived matrix $A'= 
\left(\mathbf{1}_{x-1} 
+e\,e^\intercal\right) - A^{-1}$.

\subsubsection{The determinants in \eqref{eq:final-result-1}}
The first one is
\begin{displaymath} 
{\det}_{x-1}\left(\mathbf{1}_{x-1}+\frac{1}{4}
A'
\left[\frac{1}{N} (v^\intercal
\widehat{C}v) \right]\right)^{-\frac{1}{2}}
\end{displaymath}
and using the same approach 
as above we have  
\begin{eqnarray} 
A'
\left[\frac{1}{4N} (v^\intercal
\widehat{C}v)\right] &=& 
\left[\left(\mathbf{1}_{x-1} 
+e\,e^\intercal\right) - A^{-1}\right]
\left[A- 
\left(\mathbf{1}_{x-1} 
+e\,e^\intercal\right)^{-1}\right]
\end{eqnarray}
which gives 
\begin{eqnarray}
{\det}_{x-1}\left(\mathbf{1}_{x-1}+\frac{1}{4}
A'
\left[\frac{1}{N} (v^\intercal
\widehat{C}v) \right]\right)^{-\frac{1}{2}}
&=& 
{\det}_{x-1}\left(\left(\mathbf{1}_{x-1} 
+e\,e^\intercal\right)A+
A^{-1}
\left(\mathbf{1}_{x-1} 
+e\,e^\intercal\right)^{-1} 
-
\mathbf{1}_{x-1}
\right)^{-\frac{1}{2}}\nonumber
\end{eqnarray}
The square root and inverse square root of $\left(\mathbf{1}_{x-1} 
+e\,e^\intercal\right)$ can be computed. Hence the determinant is
${\det}_{x-1}\left(Q+1/Q-
\mathbf{1}_{x-1}
\right)^{-\frac{1}{2}}$
where $Q=\left(\mathbf{1}_{x-1} 
+e\,e^\intercal\right)^{\frac{1}{2}}A\left(\mathbf{1}_{x-1} 
+e\,e^\intercal\right)^{\frac{1}{2}}$,
which is again $\prod_i \left(\lambda_i+1/\lambda_i-1\right)$
where $\lambda_i$ are the eigenvalues of $Q$.
We assume that all eigenvalues of $Q$ are positive as otherwise $A$ would not be positive.
The least value of each factor is attained at $\lambda_i=1$, and is $1+1-1=1$, and the first determinant is hence well-defined for all admissible matrices $A$.

The second determinant in \eqref{eq:final-result-1} is
\begin{displaymath} 
 {\det}_{x-1}\left(\mathbf{1}_{x-1}-
A'
\left[\frac{1}{4N} (v^\intercal
\frac{\widehat{C}(\ii\Omega)}{\widehat{C}-(\ii\Omega)} v) \right]\right)^{-\frac{1}{2}}\nonumber
\end{displaymath}
For each mode $i$, the combination $\frac{\widehat{C}(\ii\Omega)}{\widehat{C}-(\ii\Omega)}$ gives $\frac{\mu_i^2}{\mu_i^2-1}(\ii\Omega^{(i)})-\frac{\mu_i}{\mu_i^2-1}\mathbf{1}_2^{(i)}$. 
Hence using the inverse matrix $\left(M^{(i)}\right)^{-1}$ from \eqref{eq:inverse-M} we have
\begin{eqnarray}
\frac{1}{4N}
(v^\intercal
\frac{\widehat{C}(\ii\Omega)}{\widehat{C}-(\ii\Omega)} v)
&=&
-\frac{1}{2N}\Big( 
\sum_{i\in\,\mathrm{subset}\, A}
\frac{\mu_i^2}{\mu_i^2-1}
\left(\frac{1}{\mu_i A^{-1}+2\mu_i^{-1}A'+J}-
\frac{1}{\mu_i A^{-1}+2\mu_i^{-1}A'-J}\right)+
\nonumber \\
&& 
\sum_{i\in\,\mathrm{subset}\, A}
\frac{\mu_i}{\mu_i^2-1}
\left(\frac{1}{\mu_i A^{-1}+2\mu_i^{-1}A'+J}+
\frac{1}{\mu_i A^{-1}+2\mu_i^{-1}A'-J}\right)
\Big)
\end{eqnarray}
In a setting where all $\mu_i\gg 0$ each term in the sums is smaller than in the previous expression, and it seems reasonable to approximate the second determinant as
\begin{equation} 
 {\det}_{x-1}\left(\mathbf{1}_{x-1}-
A'
\left[\frac{1}{4N} (v^\intercal
\frac{\widehat{C}(\ii\Omega)}{\widehat{C}-(\ii\Omega)} v) \right]\right)^{-\frac{1}{2}}\approx 1
\end{equation}

\subsubsection{Solution at finite $A$}
One solution of \eqref{eq:self-consistency-solution-lowest-order} is when $A$ is a matrix which in a suitable sense is finite (not divergent). 
In the modified (truncated) set-up where all $\mu_i$ are large compared to unity 
we then have the simple relations
\begin{equation}
A- 
\left(\mathbf{1}_{x-1} 
+e\,e^\intercal\right)^{-1}
\approx \frac{N_A}{N}A\quad 
\Rightarrow \quad A \approx \frac{N}{N-N_A} \left(\mathbf{1}_{x-1} 
+e\,e^\intercal\right)^{-1}
\end{equation}
from which we also have
\begin{equation}
 A^{-1} \approx \frac{N-N_A}{N} \left(\mathbf{1}_{x-1} 
+e\,e^\intercal\right)\qquad
A' \approx \frac{N_A}{N} \left(\mathbf{1}_{x-1} 
+e\,e^\intercal\right)
\end{equation}
For this solution the first determinant of above is
\begin{equation}
{\det}_{x-1}\left(\mathbf{1}_{x-1}+\frac{1}{4}
A'
\left[\frac{1}{N} (v^\intercal
\widehat{C}v) \right]\right)^{-\frac{1}{2}}
= 
\left(
\frac{1-\frac{N_A}{N}+(\frac{N_A}{N})^2}{1-\frac{N_A}{N}}\right)^{-\frac{x-1}{2}}
\end{equation}
As the expression for $A$ diverges when $N_A$ tends to $N$ it is clear that this solution is not always valid.
More precisely,
the condition $\mu_i A^{-1}\gg 2\mu_i^{-1}A'$
here means
$\mu_i^2  \gg 2
\frac{N_A}{N-N_A}$, which can be satisfied for 
$N_A\ll N$, but not always satisfied when $N_A$ becomes comparable to $N$.
Nevertheless, when these approximations can be made
we can neglect all terms in the integral in \eqref{eq:final-result-1}
except 
$
{\rm e}^{\frac{i}{4}\mathrm{Tr}\left[Jv^T\Omega v \right]}
\,
{\rm e}^{-\frac{1}{4}\Tr_{x-1}\left[
A^{-1}
v^\intercal
\widehat{C}v \right]}$.
This integral was carried out in
eq.~16 and eq.~B42 in \cite{3authors} and gives
\begin{eqnarray}
\frac{1}
{(2\pi)^{N_A(x-1)}}
\int_{\mathbb{R}^{2N_A(x-1)}}
dv\,
{\rm e}^{\frac{i}{4}\mathrm{Tr}\left[Jv^T\Omega v \right]}
\,
{\rm e}^{-\frac{1}{4}\Tr_{x-1}\left[
A^{-1}
v^\intercal
\widehat{C}v \right]} && \nonumber \\ 
\approx 
\prod_{i\in\,\mathrm{subset}\, A}
\frac{2^x}
{\left(\frac{N-N_A}{N}\mu_i +1\right)^x - \left(\frac{N-N_A}{N}\mu_i -1\right)^x } &&
\end{eqnarray}
Including also the determinants in \eqref{eq:final-result-1}
discussed above we have
\begin{eqnarray}
\label{eq:final-result-4}
\left\langle\Tr_A
\left[\rho_{C_A}^x\right]\right\rangle
&\approx& 
\left(
\frac{1-\frac{N_A}{N}+(\frac{N_A}{N})^2}{1-\frac{N_A}{N}}\right)^{-\frac{x-1}{2}} 
\nonumber \\
&&
\prod_{i\in\,\mathrm{subset}\, A}
\frac{2^x}
{\left(\frac{N-N_A}{N}\mu_i +1\right)^x - \left(\frac{N-N_A}{N}\mu_i -1\right)^x }
\end{eqnarray}
Differentiating with respect to $x$ at $x=1$ when
$\left(\frac{N-N_A}{N}\mu_i -1\right)> 0$
gives
\begin{eqnarray}
\label{eq:final-result-5}
\left\langle\Tr_A
\left[-\rho_{C_A}\log\rho_{C_A}\right]\right\rangle
&=& 
-\frac{1}{2}\log\left(
\frac{1-\frac{N_A}{N}+(\frac{N_A}{N})^2}{1-\frac{N_A}{N}}\right)
-N_A\log 2 
\nonumber \\
&+&
\sum_{i\in\,\mathrm{subset}\, A}
\Bigg[
\frac{1}{2}
\left(\frac{N-N_A}{N}\mu_i +1\right)\log\left(\frac{N-N_A}{N}\mu_i +1\right)
\nonumber \\
&&\quad -  \frac{1}{2}
\left(\frac{N-N_A}{N}\mu_i -1\right)\log\left(\frac{N-N_A}{N}\mu_i -1\right) 
\Bigg]
\end{eqnarray}
where the first term (from the determinant) is of order one and always negligable compared to the rest.
Comparing to \eqref{eq:entropy}
we see that 
\textit{the expected entropy of a subset $A$ of dimension $N_A$ is the same as the entropy of a fictitious thermal state on the same modes, where all symplectic eigenvalues of been scaled with the common factor $\frac{N-N_A}{N}$.}

Qualitatively the expression in
\eqref{eq:final-result-5} has similarity with the expected form of the Page curve: the entropy starts from zero, has a maximum somewhere in the middle, and goes back to zero when of $N-N_A\ll N$.
However, eventually then 
$\frac{N-N_A}{N}\mu_i -1 < 0$ for some $\mu_i$ after which the formula is no longer valid and in that limit we already the solution is not valid. To have it valid for any $N_A$ not very small we had to modify the model and exclude modes with symplectic eigenvalues close to one, as discussed in Section~\ref{sec:Gaussian-states}.

\subsection{An analysis beyond quadratic integrals}
\label{sec:beyond-quadratic-integrals}
Consider again the exponents in \eqref{eq:final-result-1}:
\begin{displaymath}
{\rm e}^{\frac{i}{4}\mathrm{Tr}_{x-1}\left[Jv^T\Omega v \right]
-\frac{1}{4}\Tr_{x-1}\left[
A^{-1}
v^\intercal
\widehat{C}v \right]
-\frac{1}{2}\Tr_{x-1}
\left[A' v^\intercal \widehat{C}^{-1}
v\right]
-\frac{1}{16N}\Tr_{x-1}
\left[A'
v^\intercal
(\ii\Omega)
v
\right]^2}
\end{displaymath}
If $A'$ is positive the last term can be written
\begin{eqnarray}
{\rm e}^{\frac{1}{16N}\Tr_{x-1}
\left[
(v^\intercal
\Omega
v) A'
\right]^2}&=&
\left(\frac{2N}{\pi}\right)^{\frac{(x-1)(x-2)}{4}}
\int dY\, {\rm e}^{N\Tr_{x-1}Y^2+\frac{\ii}{2}\Tr_{x-1}
\left[
(A')^{\frac{1}{2}}Y
(A')^{\frac{1}{2}}
v^\intercal
\Omega
v
\right]} \nonumber \\
&=&
\left(\frac{2N}{\pi}\right)^{\frac{(x-1)(x-2)}{4}}
\left(\det A'\right)^{\frac{x-2}{2}}
\int dY\, {\rm e}^{N\Tr_{x-1}(A'Y)^2+\frac{\ii}{2}\Tr_{x-1}
\left[
(v)^\intercal
\Omega
v) A' Y A'
\right]} \nonumber \\
&=&
\left(\frac{2N}{\pi}\right)^{\frac{(x-1)(x-2)}{4}}
\left(\det A'\right)^{-\frac{x-2}{2}}
\int dY\, {\rm e}^{N\Tr_{x-1}((A')^{-1}Y)^2+\frac{\ii}{2}\Tr_{x-1}
\left[
(v)^\intercal
\Omega
v)  Y
\right]} \nonumber
\end{eqnarray}
where $Y$ is an $(x-1)\times(x-1)$-dimensional matrix integrated over the flat measure and one could use either of the three representations, whichever is most convenient.

One can now do the Gaussian integral over $v$ which will give aa determinant where $Y$ enters in a similar way to $J$.
However, by the Gaussian weight $Y\sim N^{-\frac{1}{2}}$
while $Y\sim N^{0}$. Hence it seems to be consistent to neglect this quartic term in the exponent.

\section{Qualitative and quantitative aspects of application to Hawking radiation}
The main facts of the theory of Hawking radiation are  compactly stated using  the Planck units $m_P=2.2\times 10^{-8}\,{\rm kg}$, 
$l_P=1.6 \times 
 10^{-35}
\,{\rm m}$
and  
$t_P=5.4\times 
10^{-44}\,{\rm s}$
~\footnote{\,Compare \textit{e.g.} to the standard Wikipedia entry on the topic 
\cite{Hawking-radiation-wikipedia} which is full of dimensional factors.}.
Focusing on a spherical electrically neutral (Schwarzschild) black hole, its radius is 
$r_S=2\, l_P \left(\frac{M}{m_P}\right)$ and its Hawking temperature is
$T_H=\frac{1}{8\pi}
T_p
\left(\frac{M}{m_P}\right)^{-1}$
where $T_p=\frac{m_P c^2}{k_B}=1.4\times 10^{32}\,\rm{K}$ is the Planck temperature, $c=3.0\times 10^8\,\rm{m/s}$
is the speed of light and 
$k_B=
1.4 \times 10^{-23}\,({\rm kg} \cdot {\rm m}^2)/({\rm s}^2 \cdot {\rm K})$
is Boltzmann's constant.
For an astrophysical black hole the ratio $\frac{M}{m_P}$
is a large number, so that $T_H$, the large pre-factor notwithstanding, is a very low
temperature. 
For $M$ the mass of the sun 
$\frac{M}{m_P}\approx 10^{38}$ and
$T_H\approx 6 \times 10^{-8}\,{\rm K}$.

An ideal black body with area $A$, temperature $T$ and emissivity $\epsilon$ emits by the Stefan-Boltzmann law 
at a power 
$\sigma \epsilon A T^4$ where $\sigma=5.6\times 10^{-8}\, {\rm kg}/({\rm s}^3 \cdot {\rm K}^4)$ is the Stefan-Boltzmann constant.
The emission process from a black hole is considerably more complex, and depends on which particle species are taken into account and the absorption coefficients of different modes by the black hole ("grey-body factors").  
According to numerical calculations pioneered by Don Page the radiation power expressed as expected mass loss per unit time is
\begin{equation}
    \frac{dM}{dt}=-\kappa\frac{m_P}{t_P}  \left(\frac{M}{m_P}\right)^{-2}
\end{equation}
where $\kappa$ is a numerical factor
which depends on the number and kind of particle species; Page estimated it as $10^{-4}$ or lower~\cite{Page2005}.
The remaining mass as function of time is then 
$M(t)=\left(M_{\rm init}^3-
3\kappa\frac{t}{t_P} m_P^{3}
\right)^{\frac{1}{3}}
$ and the time until the whole black hole will have evaporated is
$t_{M_{\rm init}}=
\frac{t_P}{3\kappa} 
\left(\frac{M_{\rm init}}{m_P}\right)^{3}
$. For an astrophysical black hole this time is enormously longer than the life-time of the universe.

Hawking's theory is of radiation produced by a stationary black hole, and the change of the black hole by the outgoing radiation is not taken into account. Hawking's theory hence only applies over a finite time period in which the black hole can be considered unchanged. To a finite time corresponds discrete frequencies, and Hawking radiation from an evaporating black hole is hence discretised in modes of different frequency (or modes representing different frequency bands), each of these in thermal equilibrium. In Hawking's theory the length of the time periods are somewhat arbitrary, by other considerations they should not be too short as well as not too long. In earlier work \cite{5authors,3authors} we have chosen a time 
(an "epoch") such that the black hole radiates away one Planck mass, which gives
$\Delta t_{M}= \frac{t_P}{\kappa} \left(\frac{M_{\rm init}}{m_P}\right)^{2}
$. For a solar mass black hole the epoch is about
$10^{36}\,{\rm s}$, also much longer than the age of the universe (which is about $4\times 10^{17}\,{\rm s}$).

With the choice of epoch as the characteristic time the frequency discretization scale is
$\Delta \omega_{M}=t_P^{-1} \kappa \left(\frac{M_{\rm init}}{m_P}\right)^{-2}$ and the ratio of mode energy 
in the $s$ wave to thermal energy is
\begin{equation}
\label{eq:modes-with-k}
\frac{k\cdot \hbar\Delta \omega_{M}}
{k_B T_H(M)}
= 
k\cdot 8\pi \kappa 
\left(\frac{M}{m_P}\right)^{-1}
\end{equation}
These are the towers of modes referred to in Section~\ref{sec:Gaussian-states}, one for each epoch.
For a black hole in three-dimensional space these are not the only ones; there are also those with non-zero angular momentum which will have different absorption coefficients (the grey body factor phenomenon). As described by Page in \cite{Page2005} these modes behave as having mode temperatures lower than the Hawking temperature and will contribute relatively little to the total energy and entropy carried by the modes. In this investigation, as in \cite{5authors,3authors} and many others, these higher angular momentum modes have been ignored. 

Given now \eqref{eq:modes-with-k}, in a given epoch there are about $\frac{1}{8\pi \kappa} 
\left(\frac{M}{m_P}\right)$ modes that are excited \textit{e.g.} for which the expected number of quanta in the mode is appreciably larger than zero.
As there are
 by construction  $\frac{M_{\rm init}}{m_P}$ epochs,
 the total number of excited modes in the life-time of the block hole is about
 $\frac{1}{8\pi \kappa}\sum_{n} \frac{M_{\rm init}-n m_P}{m_P}=\frac{1}{16\pi \kappa}\left(\frac{M}{m_P}\right)^2$ excited modes in total. This is the number $N$ of total modes in a finite-mode model of Hawking radiation used throughout this investigation with, referring to  
 Section~\ref{sec:Gaussian-states} the cut-off on symplectic eigenvalues taken as $\mu>1+\epsilon$.
$N$ does not depend 
on the choice of the time intervals, be they epochs or another one. Longer time intervals lead to fewer intervals with more excited modes in each of them, and vice versa.

On top of Hawking's prediction of the thermal nature of single modes in one epoch there is also Wald's prediction that these modes are uncorrelated~\cite{Wald75}. For modes in different epochs, a theory of radiation generated around a stationary black hole is not sufficient. Generally the emission probability of a later Hawking quantum could depend on what emissions already happened. 
If one would have a generally accepted theory of back-reaction these effects could in principle presumably be calculated, but would depend on further considerations than Hawking's original theory. Hence, we have considered the problem as posed by given correlations 
$\widehat{C}$ in each epoch $l$. The number of excited modes in any epoch is then by above not larger than about $\sqrt{N}$, \textit{i.e.} the blocks formed by these modes are each one of them relatively small. This estimate was used to simplify the discussion of one type of fluctuation determinants in 
Section~\ref{sec:fluctuations-A}.

The same scaling appears in the expected number of quanta of the most highly excited modes in each epoch. Those are the ones of lowest frequency
\textit{i.e.} $k=1$ in \eqref{eq:modes-with-k}
for which $\langle n \rangle \approx 
\frac{1}{4\pi \kappa} 
\left(\frac{M}{m_P}\right)$, which is about $\sqrt{N}$ for the early epochs (largest mass).

When $\mu$ tends to one the derived parameter  
$\lambda=\frac{N\mu}{\mu^2-1}$ 
describing the unperturbed problem 
(see \eqref{eq:unperturbed-solution}, in Section \ref{sec:unperturbed-problem-case-A})
tends to infinity relative to $N$. These values of $\mu$ are for the modes of frequency approaching Hawking thermal frequency in their respective epoch, hence weakly excited or almost not excited at all. 
When a mode is constrained to be close to the ground state it has little leeway to entangle other modes,
which is the logic behind the ansatz pursued in 
Section~\ref{sec:approximate-calculation}
where only modes of $\mu>\Lambda\gg 1$ are taken into account, so that $\frac{\mu}{\mu^2-1}$ can approximated by $\mu^{-1}$.

\section{Use of AI}
At various points in this investigations the AI agents chatGPT (Open~AI) and Claude (Anthropic) were used, and results from them have been retained for minor algebraic points. 
Both agents proposed several routes which eventually did not lead anywhere, the most interesting of those was a primal and dual optimization formulation of the central variational task proposed by ChatGPT.
Although we did not find any use of this formulation, we include it for possible future reference as
Appendix~\ref{sec:primal-dual-optimization}.

Otherwise we find ourselves as to the use of AI in the problems addressed here in agreement with the opinion 
recently stated by Sabine Hossenfelder in a Youtube short~\cite{Sabine-short}:
\begin{quotation}
\textit{
 I think of the current generation of models not able to do it} [\ldots] \textit{When it comes to Physics, they are just not particularly good. They can't think about it. They'll, you know, reliably quote textbook stuff to you, all right, but already that is mostly incomprehensible if you do not know what you are looking at} [\ldots]
 \textit{There is clearly at the moment this entire 
conceptual knowledge like what is that we actually want to do in research? It is not there.
 }
\end{quotation}
Or, possibly, we did not use these tools in the best way~\footnote{\,And if so we are in good company}.

\section{Primal and dual optimization formulation}
\label{sec:primal-dual-optimization}
The material in this Appendix was proposed by the AI agent chatGPT (Open AI), only the text is by the authors.
\label{sec:primal-dual-optimization}
\subsection{Primal optimization problem}
Let $f(x)=\frac{1}{2x}+\sqrt{\frac{1}{N^2}+\frac{1}{4x^2}}$ be the functional relation between matrices $D$ and $D'$ 
used in Lemma~\ref{lemma:simplifying-relations-B-and-combination}
and let $F(x)=\log x +\frac{1}{2}\sqrt{1+\frac{4x^2}{N^2}}-\frac{1}{2}\log\left(1+\sqrt{1+\frac{4x^2}{N^2}}\right)$ be the primitive function of $f(x)$. 
\begin{lemma}
\label{lemma:primal-formulation}
The last equality
in Lemma~\ref{lemma:simplifying-relations-B-and-combination}
is equivalent to the stationary points of the optimization problem (primal formulation)
\begin{eqnarray}
x=\{-\ii A_l\}\qquad C=Q+x 
\qquad \mathrm{St.}_{x} \left[N\Tr\left[F(D(C(x)))\right]-\sum_l \Tr\left[-\ii A_l\widehat{C}_l\right]\right] 
\end{eqnarray}
where $D$ is the symplectic diagonalization of $C$, according to $SCS^\intercal = D$.
Hence $C$ must be positive definite,
$C\succ 0$.
The term $\mathrm{St.}$ means stationary 
point of the functional~\footnote{$\,$This result and the proof were suggested by the AI agent ChatGPT. It is not claimed that the stationary variation is well-posed as a minimum or maximum   \textit{i.e.} that the functional is bounded from below or above.}.
\end{lemma}
\noindent
Proof: let the variation of $-\ii A_l$ be $\delta x_l$.
The variation of the second term in the functional 
is $-\Tr\left[\delta x_l \widehat{C}_l\right]$ and the 
variation of the first term is
$N\Tr\left[f(D(x))\delta D(x)\right]$.
To determine this we note that
\begin{equation}
    \delta D = \delta S C S^{\intercal} + S \delta x_l S^{\intercal} + S C \delta S^{\intercal}
\end{equation}
and hence, using $K=\delta S S^{-1}$,
\begin{equation}
N\Tr\left[f(D(x))\delta D(x)\right] =
N\Tr\left[
f(D)KD
+
S^{\intercal} f(D) S \delta x_l + f(D) DK^{\intercal}
\right]
\end{equation}
The middle term gives the variational equation as required. The first and the last can be written
$N\Tr\left[Df(D)\left(K+K^\intercal\right)\right]$ using that $D$ commutes with $f(D)$, and cyclicity of the trace.
The matrix $K$ must be a generator of symplectic transformations and hence satisfy $K\Omega + \Omega K^\intercal=0$
which is also $\Omega K \Omega = K^\intercal$. 
Now $D f(D)$ is a diagonal matrix of symplectic eigenvalues (twice repeated). Hence $\Tr\left[D f(D) \Omega K \Omega\right]=
\Tr\left[\Omega^2 D f(D) K\right]=-\Tr\left[D f(D) K\right]$. Hence the two terms cancel, and the equality follows. 

It is useful to restate 
Lemma~\ref{lemma:primal-formulation} 
emphasizing what are the variables and how they are connected:
\begin{lemma}
\label{lemma:primal-formulation-restate}
In the primal formulation the variables are the block diagonal matrices $-\ii A_l$ which 
yield the matrix $C=Q+\sum_l -\ii A_l$.
This symmetric matrix has a symplectic representation
$C=SDS^\intercal$.
In the primal problem it is hence a direct consequence of the definitions that
for the off-block diagonals we have
\begin{equation}
\Pi_k\left[SDS^\intercal\right]\Pi_l = 
\Pi_k\left[Q\right]\Pi_l
\qquad\hbox{(for $k\neq l$)}
\end{equation}
On the other hand, the non-trivial content of the primal problem are the block diagonal constraints
\begin{equation}
\Pi_l\left[S^\intercal f(D)S\right]\Pi_l =
\frac{1}{N}\widehat{C}
\qquad\hbox{(for one block $l$)}
\end{equation}
\end{lemma}
\noindent
The constrained optimization problem 
in Lemma~\ref{lemma:primal-formulation}
can be rewritten using a Lagrange multiplier $Z$ such that
\begin{equation}
\mathrm{St.}_{C\succ 0}
\mathrm{St.}_{A_l,Z}
\left[N\Tr F(D(C)) -\sum_l \Tr\left[-\ii A_l \widehat{C}_l\right]
- \Tr\left[Z\left(C-Q+\ii\sum_l A_l\right)\right]\right]
\end{equation}
Here $Z$ can be chosen a symmetric matrix.
Variation over $A_l$
results in the constraint $\Pi_l Z \Pi_l= \widehat{C}_l$ and the variational problem in Lemma~\ref{lemma:primal-formulation} can then  
alternatively be written
\begin{equation}
\label{eq:primal-with-Z}
\mathrm{St.}_{Z}\Bigg[
\mathrm{St.}_{C\succ 0}\,
\Big[
    N\Tr F(D(C)) 
    - \Tr\left[ZC\right]
\Big]    
+
\Tr\left[ZQ\right]    
\Bigg]
\quad\hbox{subject to $\Pi_l Z \Pi_l= \widehat{C}_l$}
\end{equation}
The variation of \eqref{eq:primal-with-Z} with respect to $C$ gives
\begin{equation}
\label{eq:variation-wrt-C}    N\Tr\left[ f(D) S\delta C S^\intercal\right]
    = \Tr\left[ \delta C Z\right]
\end{equation}
which means that 
$NS^\intercal f(D) S = Z$.
We then have
\begin{eqnarray}
\Tr\left[ZC\right]
&=& N\Tr\left[S^\intercal f(D) S C\right]
= N\Tr\left[f(D) D\right]
\end{eqnarray}
so that
\begin{equation}
    N\Tr F(D(C)) 
    - \Tr\left[ZC\right]
=2N\sum_i \left[F(\lambda_i) - f(\lambda_i)\lambda_i
\right]
\end{equation}

\subsection{Dual optimization problem}
Let $\nu_i = f(\lambda)$. Then $G(\nu_i)=F(\lambda_i)-\nu_i\lambda_i$ is the Legendre transform of the function $F$. On the other hand,
according to \eqref{eq:variation-wrt-C} 
the $\nu_i$ are the symplectic eigenvalues of the matrix $Z/N$ as determined by stationarity under variation of $C$.
Let $D'$ be the diagonal matrix holding the symplectic eigenvalues of $Z/N$, such that $D'
= S'(Z/N) (S')^\intercal$ with some symplectic transformation $S'$. 
The dual optimization problem is the variational problem with respect to $Z$:
\begin{equation}
\label{eq:dual-with-Z}
\mathrm{St.}_{Z}\Bigg[
    N\Tr\, G(D'(Z))
+\Tr\left[ZQ\right]    
\Bigg]
\quad\hbox{subject to $\Pi_l Z \Pi_l= \widehat{C}_l$}
\end{equation}
The variation is 
$N\Tr\left[G'(D'(Z))\delta D'(Z)\right]
+\Tr\left[Q\delta Z\right]
$.
To simplify further,
if
$G(\nu_i) = F(\lambda_i(\nu_i)) - \nu_i\lambda_i(\nu_i)$,
the inverse transform is given by
$G'(\nu_i)=
-\lambda_i$,
and the inverse relation between the functions is 
$F(\lambda_i) =
G(\nu_i(\lambda_i)) + 
\nu_i(\lambda_i)\lambda_i$.
The inverse function is
$f^{-1}(x)=\frac{y}{y^2-\frac{1}{N^2}}\approx y^{-1}$,
and hence 
$\lambda_i(\nu_i)=f^{-1}(\nu_i)$.
Inserting the expressions
for $F$ and $f$ this leads to a somewhat simpler expression for $G$, namely
$G(z) = -\frac{1}{2}\log\left(z^2-\frac{1}{N^2}\right)+\hbox{Const.}$
and $G'(z)=-f^{-1}(z)$.
The variation of $D'(Z)$ is
\begin{eqnarray}
\delta D'(Z) &=&
\frac{1}{N}
\delta \left[
S'
Z (S')^{\intercal}
\right] \nonumber \\
&=&
\frac{1}{N}
\left[
K'S'
Z (S')^{\intercal}+
S'
\delta Z (S')^{\intercal}
+
S'
Z (S')^{\intercal} (K')^{\intercal}
\right]
\end{eqnarray}
where $K'$ is an element of the symplectic algebra. The two terms involving $K'$ and $(K')^\intercal$ cancel in $\Tr \left[G(D'(Z))\delta D'(Z)\right]$. Hence
\begin{lemma}
\label{lemma:dual-optimization-variation}
The dual optimization  variational equations are
\begin{equation}
\Tr\left[ 
f^{-1}(D')
S'
\delta Z (S')^{\intercal}  \right]
= \Tr\left[Q \delta Z\right]
\end{equation}
which means
\begin{equation}
\Pi_k\left[ (S')^{\intercal} f^{-1}(D') S'\right]\Pi_l
= \Pi_k\left[ Q\right] \Pi_l\qquad\hbox{(for block indices $k\neq l$)} 
\end{equation}

\end{lemma}
\noindent
As for the primal problem in Lemma~\ref{lemma:primal-formulation-restate} it is useful to restate the dual optimization problem emphasizing what are the variables:

\begin{lemma}
\label{lemma:dual-formulation-restate}
In the dual formulation the variable is the symmetric  matrix $Z$ 
which has a symplectic representation
$Z=NS' D'(S')^\intercal$ where the
placement of the factor $N$ is conventional.
The block diagonal components of $Z$ are fixed.
Hence, 
in the dual problem it is a direct consequence of the formulation that
for the block diagonals we have
\begin{equation}
\Pi_l\left[S'D'(S')^\intercal\right]\Pi_l = \frac{1}{N}
\widehat{C}_l
\qquad\hbox{(for a block $l$)}
\end{equation}
On the other hand, the non-trivial content of the dual problem are the off-block diagonal constraints
\begin{equation}
\Pi_k\left[(S')^\intercal f^{-1}(D')S'\right]\Pi_l =
\Pi_k\left[Q\right]
\Pi_l
\qquad\hbox{(for $k\neq l$)}
\end{equation}
\end{lemma}
\noindent
For the two formulations to give equivalent solution, it has to hold that  $D'=f(D)$
and $S'=S^{\intercal}$. For the control variable in the dual formulation we then have
$Z=N (S')D'(S')^\intercal=NS^\intercal f(D)S$, where the second equality
is already given as \eqref{eq:variation-wrt-C} derived in the primal problem formulation.
The secondary control variable $C$ in the primal problem formulation is on the other hand 
$C=SDS^\intercal=(S')^\intercal f^{-1}(D')S'$
where from 
Lemma~\ref{lemma:dual-optimization-variation}
the off-block components of $C$ are the same as the off-block components of $Q$. Hence,
if $C=Q-\ii\sum_l A_l$ the primary control variables $A_l$ in the primal problems have to be block diagonal, as is assumed in the primal formulation.

\end{widetext}
\end{document}